\documentclass[journal]{IEEEtran}
\usepackage{latexsym}
\usepackage{amssymb}
\usepackage{amsmath,bm}
\usepackage{array}
\usepackage{upgreek}

\usepackage[dvips]{graphicx,xcolor}
\usepackage[dvipsnames]{xcolor}

\usepackage[T1]{fontenc}
\usepackage{lmodern}
\usepackage{textcomp}
\usepackage{mathrsfs}
\newcommand{\DeLL}{

\documentclass{article}
\usepackage{sita2026}
\usepackage{graphicx,color}
\usepackage{latexsym}
\usepackage{amssymb}
\usepackage{amsmath,bm}
\usepackage{array}
\usepackage{upgreek}

\AtBeginDvi{}
}

\begin{document}

\date{ }
\title{
New Outer Bound for Distributed Hypothesis Testing
in the Case of Two Sides Data Compression
}
\author{
Yasutada Oohama 
\thanks{
Y. Oohama is with 
University of Electro-Communications,
1-5-1 Chofugaoka Chofu-shi, Tokyo 182-8585, Japan.
}%
}
\markboth{
}
{
}
\maketitle

\begin{abstract}
We consider a communication 
system in which data generated at two points 
with correlation is separately encoded at each 
point and sent to an information processing 
center. At the information processing 
center, a simple hypothesis test is 
conducted for the simultaneous distribution 
of the data generated at the two points. 
In the information processing center a 
side information having some correlation 
with the correlated sources is also available for 
the hypothesis testing. 
In this paper we explicitly derive a new our bound 
of the region indicating the trade-off between the 
two rate constraints and the power exponent.  
\end{abstract}
\newcommand{\sitaTwoKooSixAbst}{
Statistical inference under the frame work of distributed 
source coding was posed by Berger in 1979. Regarding this 
problem, although some important partial 
solutions have been obtained by intensive research so far, 
it is generally unresolved. In this paper, we consider 
the hypothesis testing problem based on output data from  
two distributed encoders. We deal with the case where one 
of the two distributed encoders is an identity map. 
In this case we explicitly derive an upper bound of 
the optimum power exponent. This upper bound 
together with some analytical argument yields the converse coding 
theorem for the multiterminal zero rate hypothesis testing problem.
}

\maketitle

\arraycolsep 0.5mm 


\AtBeginDvi{}

\newcommand{\Fig}{FigSn}



%
%
\newcommand{\bc}{\begin{center}}  %
\newcommand{\ec}{\end{center}}
\newcommand{\befi}{\begin{figure}[h]}  %
\newcommand{\enfi}{\end{figure}}
\newcommand{\bsb}{\begin{shadebox}\begin{center}} %
\newcommand{\esb}{\end{center}\end{shadebox}}
\newcommand{\bs}{\begin{screen}}     %
\newcommand{\es}{\end{screen}}
\newcommand{\bib}{\begin{itembox}}   %
\newcommand{\eib}{\end{itembox}}
\newcommand{\bit}{\begin{itemize}}   %
\newcommand{\eit}{\end{itemize}}
\newcommand{\defeq}{:=}
\newcommand{\qed}{\hbox{\rule[-2pt]{3pt}{6pt}}}
\newcommand{\beq}{\begin{equation}}
\newcommand{\eeq}{\end{equation}}
\newcommand{\beqa}{\begin{eqnarray}}
\newcommand{\eeqa}{\end{eqnarray}}
\newcommand{\beqno}{\begin{eqnarray*}}
\newcommand{\eeqno}{\end{eqnarray*}}
\newcommand{\ba}{\begin{array}}
\newcommand{\ea}{\end{array}}
\newcommand{\vc}[1]{\mbox{\boldmath $#1$}}
\newcommand{\lvc}[1]{\mbox{\scriptsize \boldmath $#1$}}
\newcommand{\svc}[1]{\mbox{\scriptsize\boldmath $#1$}}

\newcommand{\wh}{\hat}
\newcommand{\wt}{\tilde} 

\newcommand{\ts}{\textstyle}
\newcommand{\ds}{\displaystyle}
\newcommand{\scs}{\scriptstyle}
\newcommand{\vep}{\varepsilon}
\newcommand{\rhp}{\rightharpoonup}
\newcommand{\cl}{\circ\!\!\!\!\!-}
\newcommand{\bcs}{\dot{\,}.\dot{\,}}
\newcommand{\eqv}{\Leftrightarrow}
\newcommand{\leqv}{\Longleftrightarrow}

\newtheorem{co}{Corollary} 
\newtheorem{lm}{Lemma} 
\newtheorem{Ex}{Example} 
\newtheorem{Th}{Theorem}
\newtheorem{df}{Definition} 
\newtheorem{pr}{Property} 
\newtheorem{pro}{Proposition} 
\newtheorem{rem}{Remark}

\newtheorem{cd}{Condition} 

\newcommand{\lcv}{convex } 

\newcommand{\hugel}{{\arraycolsep 0mm
                    \left\{\ba{l}{\,}\\{\,}\ea\right.\!\!}}
\newcommand{\Hugel}{{\arraycolsep 0mm
                    \left\{\ba{l}{\,}\\{\,}\\{\,}\ea\right.\!\!}}
\newcommand{\HUgel}{{\arraycolsep 0mm
                    \left\{\ba{l}{\,}\\{\,}\\{\,}\vspace{-1mm}
                    \\{\,}\ea\right.\!\!}}
\newcommand{\huger}{{\arraycolsep 0mm
                    \left.\ba{l}{\,}\\{\,}\ea\!\!\right\}}}
\newcommand{\Huger}{{\arraycolsep 0mm
                    \left.\ba{l}{\,}\\{\,}\\{\,}\ea\!\!\right\}}}
\newcommand{\HUger}{{\arraycolsep 0mm
                    \left.\ba{l}{\,}\\{\,}\\{\,}\vspace{-1mm}
                    \\{\,}\ea\!\!\right\}}}

\newcommand{\hugebl}{{\arraycolsep 0mm
                    \left[\ba{l}{\,}\\{\,}\ea\right.\!\!}}
\newcommand{\Hugebl}{{\arraycolsep 0mm
                    \left[\ba{l}{\,}\\{\,}\\{\,}\ea\right.\!\!}}
\newcommand{\HUgebl}{{\arraycolsep 0mm
                    \left[\ba{l}{\,}\\{\,}\\{\,}\vspace{-1mm}
                    \\{\,}\ea\right.\!\!}}
\newcommand{\hugebr}{{\arraycolsep 0mm
                    \left.\ba{l}{\,}\\{\,}\ea\!\!\right]}}
\newcommand{\Hugebr}{{\arraycolsep 0mm
                    \left.\ba{l}{\,}\\{\,}\\{\,}\ea\!\!\right]}}
\newcommand{\HUgebr}{{\arraycolsep 0mm
                    \left.\ba{l}{\,}\\{\,}\\{\,}\vspace{-1mm}
                    \\{\,}\ea\!\!\right]}}

\newcommand{\hugecl}{{\arraycolsep 0mm
                    \left(\ba{l}{\,}\\{\,}\ea\right.\!\!}}
\newcommand{\Hugecl}{{\arraycolsep 0mm
                    \left(\ba{l}{\,}\\{\,}\\{\,}\ea\right.\!\!}}
\newcommand{\hugecr}{{\arraycolsep 0mm
                    \left.\ba{l}{\,}\\{\,}\ea\!\!\right)}}
\newcommand{\Hugecr}{{\arraycolsep 0mm
                    \left.\ba{l}{\,}\\{\,}\\{\,}\ea\!\!\right)}}

\newcommand{\hugepl}{{\arraycolsep 0mm
                    \left|\ba{l}{\,}\\{\,}\ea\right.\!\!}}
\newcommand{\Hugepl}{{\arraycolsep 0mm
                    \left|\ba{l}{\,}\\{\,}\\{\,}\ea\right.\!\!}}
\newcommand{\hugepr}{{\arraycolsep 0mm
                    \left.\ba{l}{\,}\\{\,}\ea\!\!\right|}}
\newcommand{\Hugepr}{{\arraycolsep 0mm
                    \left.\ba{l}{\,}\\{\,}\\{\,}\ea\!\!\right|}}

\newenvironment{jenumerate}
	{\begin{enumerate}\itemsep=-0.25em \parindent=1zw}{\end{enumerate}}
\newenvironment{jdescription}
	{\begin{description}\itemsep=-0.25em \parindent=1zw}{\end{description}}
\newenvironment{jitemize}
	{\begin{itemize}\itemsep=-0.25em \parindent=1zw}{\end{itemize}}
\renewcommand{\labelitemii}{$\cdot$}

\newcommand{\iro}[2]{{\color[named]{#1}#2\normalcolor}}
\newcommand{\irr}[1]{{\color[named]{Red}#1\normalcolor}}
\newcommand{\irb}[1]{{\color[named]{Blue}#1\normalcolor}}

\newcommand{\irg}[1]{{\color[named]{Black}#1\normalcolor}}

\newcommand{\irBl}[1]{{\color[named]{Black}#1\normalcolor}}
\newcommand{\irWh}[1]{{\color[named]{White}#1\normalcolor}}

\newcommand{\irY}[1]{{\color[named]{Yellow}#1\normalcolor}}
\newcommand{\irO}[1]{{\color[named]{Orange}#1\normalcolor}}
\newcommand{\irBr}[1]{{\color[named]{Purple}#1\normalcolor}}
\newcommand{\IrBr}[1]{{\color[named]{Purple}#1\normalcolor}}
\newcommand{\irBw}[1]{{\color[named]{Brown}#1\normalcolor}}
\newcommand{\irPk}[1]{{\color[named]{Magenta}#1\normalcolor}}
\newcommand{\irCb}[1]{{\color[named]{CadetBlue}#1\normalcolor}}

\newcommand{\irOlg}[1]{{\color[named]{Black}#1\normalcolor}}

\newcommand{\irAU}[1]{{\color[named]{Magenta}#1\normalcolor}}
\newcommand{\irAE}[1]{{\color[named]{OliveGreen}#1\normalcolor}}
\renewcommand{\irAU}[1]{{\color[named]{Black}#1\normalcolor}}
\renewcommand{\irAE}[1]{{\color[named]{Black}#1\normalcolor}}

\newcommand{\irRevA}[1]{{\color[named]{Blue}#1\normalcolor}}
\newcommand{\irRevB}[1]{{\color[named]{Red}#1\normalcolor}}
\newcommand{\irRevC}[1]{{\color[named]{Red}#1\normalcolor}}

\renewcommand{\irRevA}[1]{{\color[named]{Black}#1\normalcolor}}
\renewcommand{\irRevB}[1]{{\color[named]{Black}#1\normalcolor}}
\renewcommand{\irRevC}[1]{{\color[named]{Black}#1\normalcolor}}

%
%
\newcommand{\lcov}{
                     convex }

\newcommand{\cars}{s}
\newcommand{\sigNi}{\sigma_{N_i}^2}
\newcommand{\sigN}{\sigma_{N}^2}

\newcommand{\cef}{c_i}
\newcommand{\cefsq}{c_i^2}

\newcommand{\Iset}{L}

\newcommand{\IsetA}{{\Lambda_L}}
\newcommand{\IsetB}{{\Lambda_K}}

\newcommand{\Ntn}{\mbox{\boldmath $N$}}
\newcommand{\lNtn}{\mbox{\scriptsize\boldmath $N$}}
\newcommand{\Nitn}{\mbox{\boldmath $N$}_i}
\newcommand{\lNitn}{\mbox{\scriptsize\boldmath $N$}_i}
\newcommand{\Nost}{N_{0,t}}
\newcommand{\Nast}{N_{1,t}}
\newcommand{\Nlst}{N_{L,t}}

\newcommand{\tinbNs}{\tilde{N}
                    }
\newcommand{\tiNs}{\tilde{\mbox{\boldmath $N$}}
                  }
\newcommand{\tilNs}{\tilde{\mbox{\scriptsize\boldmath$N$}}
                   }
\newcommand{\Xotn}{\mbox{\boldmath $X$}_0}
\newcommand{\lXotn}{\mbox{\scriptsize\boldmath $X$}_0}
\newcommand{\Xost}{X_{0,t}}

\newcommand{\Xatn}{\mbox{\boldmath $X$}_1}
\newcommand{\Xast}{X_{1}(t)}

\newcommand{\Xbtn}{\mbox{\boldmath $X$}_2}
\newcommand{\Xbst}{X_{2}(t)}

\newcommand{\Xltn}{\mbox{\boldmath $X$}_L}
\newcommand{\Xlst}{X_{L}(t)}
\newcommand{\Xlsn}{X_{L}(n)}

\newcommand{\Xitn}{\mbox{\boldmath $X$}_i}
\newcommand{\lXitn}{\mbox{\scriptsize\boldmath $X$}_i}
\newcommand{\Xisa}{X_{i}(1)}
\newcommand{\Xisb}{X_{i}(2)}
\newcommand{\Xist}{X_{i}(t)}
\newcommand{\Xisn}{X_{i}(n)}
\newcommand{\Xtn}{\mbox{\boldmath $X$}}

\newcommand{\hatXotn}{\hat{\mbox{\boldmath $X$}}_0}
\newcommand{\hatXost}{\hat{X}_{0,t}}

\newcommand{\tiXs}{
                  {\mbox{\boldmath $Y$}}
                  }
\newcommand{\tilXs}{
                   {\mbox{\scriptsize\boldmath $Y$}}
                   }

\newcommand{\Zatn}{\mbox{\boldmath $Z$}_1}
\newcommand{\lZatn}{\mbox{\scriptsize\boldmath $Z$}_1}
\newcommand{\Zbtn}{\mbox{\boldmath $Z$}_2}
\newcommand{\lZbtn}{\mbox{\scriptsize\boldmath $Z$}_2}

\newcommand{\rdf}{J}  

\newcommand{\Dff}{-}  
\newcommand{\coS}{S^{\rm c}} 

\newcommand{\piso}{\pi(k_1)} 
\newcommand{\pisi}{\pi(k_i)} 
\newcommand{\pisiadd}{\pi(k_{i+1})} 
\newcommand{\pisimo}{\pi(k_{i-1})} 
\newcommand{\pisj}{\pi(k_j)} 
\newcommand{\pisjmo}{\pi(k_{j-1})} 
\newcommand{\pisjadd}{\pi(k_{j+1})} 
\newcommand{\piss}{\pi(k_s)} 
\newcommand{\pissmo}{\pi(k_{s-1})} 
\newcommand{\pios}{\pi(S)} 

\newcommand{\pibi}{\pi(B_i)} 
\newcommand{\picobi}{\pi(S\Dff B_{i})}
\newcommand{\pibimo}{\pi(B_{i-1})} 
\newcommand{\picobimo}{\pi(S\Dff B_{i-1})}
\newcommand{\pibj}{\pi(B_j)} 
\newcommand{\picobj}{\pi(S\Dff B_{j})}
\newcommand{\pibs}{\pi(B_s)} 
\newcommand{\pibsmo}{\pi(B_{s-1})} 

\newcommand{\maho}{many-help-one } 
\newcommand{\Mho}{Many-help-one } 
\newcommand{\oho}{one-helps-one } 
\newcommand{\RateDist}{source coding } 

\newcommand{\One}{\rm (i)}
\newcommand{\Two}{\rm (ii)}
\newcommand{\Thr}{\rm (iii)}
\newcommand{\Fou}{\rm (iv)}
\newcommand{\Fiv}{\rm (v)}

\newcommand{\D}{\mbox{\rm d}} %
\newcommand{\E}{\mbox{\rm E}} %

\newcommand{\conv}{\mbox{\rm conv}} %
\newcommand{\rsub}{\empty}

\newcommand{\DisT}{\Sigma_d}
\newcommand{\DisTi}{\Sigma_{\tilde{d}}}
\newcommand{\Npre}{\preceq{\!\!\!\!\!|\:\:}}
\newcommand{\EP}[1]
{
\ts \frac{1}{2\pi{\rm e}}{\rm e}^{\scriptstyle \frac{2}{n}h(#1)}
}
\newcommand{\CdEP}[2]
{
\ts \frac{1}{2\pi{\rm e}}{\rm e}^{\frac{2}{n}
h(\scriptstyle #1|\scriptstyle #2)}
}
\newcommand{\MEq}[1]{\stackrel{
{\rm (#1)}}{=}}

\newcommand{\MLeq}[1]{\stackrel{
{\rm (#1)}}{\leq}}

\newcommand{\ML}[1]{\stackrel{
{\rm (#1)}}{<}}

\newcommand{\MGeq}[1]{\stackrel{
{\rm (#1)}}{\geq}}

\newcommand{\MG}[1]{\stackrel{
{\rm (#1)}}{>}}

\newcommand{\MPreq}[1]{\stackrel{
{\rm (#1)}}{\preceq}}

\newcommand{\MSueq}[1]{\stackrel{
{\rm (#1)}}{\succeq}}

\newcommand{\auxan}{{X}^n}
\newcommand{\auxbn}{{U}^n}
\newcommand{\rvxn}{\empty}
\newcommand{\vauxa}{{\vc X}}
\newcommand{\vauxb}{{\vc U}}
\newcommand{\vx}{{\empty}}
\newcommand{\lvauxa}{{\lvc X}}
\newcommand{\lvauxb}{{\lvc U}}
\newcommand{\lvx}{{\empty}}

\newcommand{\iN}{\rm (in)}
\newcommand{\ouT}{\rm (out)}

\newcommand{\markov}{\leftrightarrow}

\newcommand{\nbn}{\frac{1}{n}}
\newcommand{\ra}{\rightarrow}
\newcommand{\la}{\leftarrow}
\newcommand{\ldo}{\ldots}
\newcommand{\typi}{A_{\epsilon }^{n}}
\newcommand{\bx}{\hspace*{\fill}$\Box$}
\newcommand{\pa}{\vert}
\newcommand{\ignore}[1]{}

\newcommand{\Cls}{class NL}
\newcommand{\vSpa}{\vspace{0.3mm}}
\newcommand{\Prmt}{\zeta}
\newcommand{\pj}{\omega_n}

\newcommand{\Vcx}{\mbox{\boldmath $x$}}
\newcommand{\Vcy}{\mbox{\boldmath $y$}}

\newcommand{\nth}{\empty}

\newcommand{\VarXun}{X^n}
\newcommand{\VarYun}{Y^n}
\newcommand{\VarZum}{Y^m}

\newcommand{\VarX}{X}
\newcommand{\VarY}{Y}
\newcommand{\VarZ}{Z}

\newcommand{\calVarX}{{\cal X}}
\newcommand{\calVarY}{{\cal Y}}
\newcommand{\calVarZ}{\cal Z}

\newcommand{\calVarXun}{{\cal X}^n}
\newcommand{\calVarYun}{{\cal Y}^n}
\newcommand{\calVarZum}{{\cal Z}^m}

\newcommand{\Var}{\mbox{\bf Var}}  

\newcommand{\Dist}[1]{{#1}}

\newcommand{\OMeg}[1]{\tilde{Y}_{#1}^m}




%
%

\newcommand{\varx}{x}
\newcommand{\varxun}{x^n}
\newcommand{\varxa}{x_{1}}
\newcommand{\varxb}{x_{2}}
\newcommand{\varxn}{x_{n}}
\newcommand{\varxt}{x_{t}}

\newcommand{\VarXa}{X_{1}}
\newcommand{\VarXb}{X_{2}}
\newcommand{\VarXn}{X_{n}}
\newcommand{\VarXt}{X_{t}}

\newcommand{\vary}{y}
\newcommand{\varyun}{y^n}
\newcommand{\varya}{y_{1}}
\newcommand{\varyb}{y_{2}}
\newcommand{\varyn}{y_{n}}
\newcommand{\varyt}{y_{t}}

\newcommand{\VarYa}{Y_{1}}
\newcommand{\VarYb}{Y_{2}}
\newcommand{\VarYn}{Y_{n}}
\newcommand{\VarYt}{Y_{t}}

\newcommand{\varz}{z}
\newcommand{\varzum}{z^m}
\newcommand{\varza}{z_1}
\newcommand{\varzb}{z_2}
\newcommand{\varzm}{z_m}
\newcommand{\varzt}{z_t}

\newcommand{\VarZa}{Z_1}
\newcommand{\VarZb}{Z_2}
\newcommand{\VarZm}{Z_m}
\newcommand{\VarZt}{Z_t}

\newcommand{\tX}{\tilde{X}}
\newcommand{\tY}{\tilde{Y}}
\newcommand{\tZ}{\tilde{Z}}
\newcommand{\tZum}{\tilde{Z}^m}

\newcommand{\SZZpp}{

\newcommand{\vcc}{{c}^n}
\newcommand{\vck}{{k}^n}
\newcommand{\vcx}{{x}^n}
\newcommand{\vcy}{{y}^n}
\newcommand{\vcz}{{z}^n}
\newcommand{\vckone}{{k}_1^n}
\newcommand{\vcktwo}{{k}_2^n}
\newcommand{\vcxone}{{x}^n}

\newcommand{\vcxtwo}{{x}_2^n}
\newcommand{\vcyone}{{y}_1^n}
\newcommand{\vcytwo}{{y}_2^n}

\newcommand{\cvcx}{\check{x}^n}
\newcommand{\cvcy}{\check{y}^n}
\newcommand{\cvcz}{\check{z}^n}
\newcommand{\cvcxone}{\check{x}^n}

\newcommand{\cvcxtwo}{\check{x}_2^n}

\newcommand{\hvcx}{\widehat{x}^n}
\newcommand{\hvcy}{\widehat{y}^n}
\newcommand{\hvcz}{\widehat{z}^n}
\newcommand{\hvckone}{\widehat{k}_1^n}
\newcommand{\hvcktwo}{\widehat{k}_2^n}

\newcommand{\hvcxone}{\widehat{x}^n}

\newcommand{\hvcxtwo}{\widehat{x}_2^n}

\newcommand{\lvcc}{{c}^n}
\newcommand{\lvck}{{k}^n}
\newcommand{\lvcx}{{x}^n}
\newcommand{\lvcy}{{y}^n}
\newcommand{\lvcz}{{z}^n}

\newcommand{\lvckone}{{k}_1^n}
\newcommand{\lvcktwo}{{k}_2^n}
\newcommand{\lvcxone}{{x}^n}

\newcommand{\lvcxtwo}{{x}_2^n}
\newcommand{\lvcyone}{{y}_1^n}
\newcommand{\lvcytwo}{{y}_2^n}

\newcommand{\clvcxone}{\check{x}^n}

\newcommand{\clvcxtwo}{\check{x}_2^n}

\newcommand{\hlvckone}{\widehat{k}_1^n}
\newcommand{\hlvcktwo}{\widehat{k}_2^n}

\newcommand{\hlvcxone}{\widehat{x}^n}

\newcommand{\hlvcxtwo}{\widehat{x}_2^n}

\newcommand{\rvcc}{{C}^n}
\newcommand{\rvck}{{K}^n}
\newcommand{\rvcx}{{X}^n}
\newcommand{\rvcy}{{Y}^n}
\newcommand{\rvcz}{{Z}^n}
\newcommand{\rvccone}{{C}_1^n}
\newcommand{\rvcctwo}{{C}_2^n}
\newcommand{\rvckone}{{K}_1^n}
\newcommand{\rvcktwo}{{K}_2^n}
\newcommand{\rvcxone}{{X}^n}

\newcommand{\rvcxtwo}{{X}_2^n}
\newcommand{\rvcyone}{{Y}_1^n}
\newcommand{\rvcytwo}{{Y}_2^n}
\newcommand{\hrvcx}{\widehat{X}^n}
\newcommand{\hrvcxone}{\widehat{X}_1^n}
\newcommand{\hrvcxtwo}{\widehat{X}_2^n}

\newcommand{\lrvcc}{{C}^n}
\newcommand{\lrvck}{{K}^n}
\newcommand{\lrvcx}{{X}^n}
\newcommand{\lrvcy}{{Y}^n}
\newcommand{\lrvcz}{{Z}^n}
\newcommand{\lrvckone}{{K}_1^n}
\newcommand{\lrvcktwo}{{K}_2^n}

\newcommand{\lrvcxone}{{X}^n}
\newcommand{\lrvcxtwo}{{X}_2^n}
\newcommand{\lrvcyone}{{Y}_1^n}
\newcommand{\lrvcytwo}{{Y}_2^n}
\newcommand{\rvcci}{{C}_i^n}
\newcommand{\rvcki}{{K}_i^n}
\newcommand{\rvcxi}{{X}_i^n}
\newcommand{\rvcyi}{{Y}_i^n}
\newcommand{\hrvcxi}{\widehat{X}_i^n}
\newcommand{\vcki}{{k}_i^n}
\newcommand{\vcsi}{{s}_i^n}
\newcommand{\vcti}{{t}_i^n}
\newcommand{\vcvi}{{v}_i^n}
\newcommand{\vcwi}{{w}_i^n}
\newcommand{\vcxi}{{x}_i^n}
\newcommand{\vcyi}{{y}_i^n}

\newcommand{\vcs}{{s}^n}
\newcommand{\vct}{{t}^n}
\newcommand{\vcv}{{v}^n}
\newcommand{\vcw}{{w}^n}
}

\newcommand{\vca}{{\vc a}}
\newcommand{\vcb}{{\vc b}}
\newcommand{\vcc}{{\vc c}}
\newcommand{\vck}{{\vc k}}
\newcommand{\vcx}{{\vc x}}
\newcommand{\vcy}{{\vc y}}
\newcommand{\vcz}{{\vc z}}
\newcommand{\vckone}{{\vc k}_1}
\newcommand{\vcktwo}{{\vc k}_2}
\newcommand{\vcxone}{{\vc x}_1}
\newcommand{\vcxtwo}{{\vc x}_2}
\newcommand{\vcyone}{{\vc y}_1}
\newcommand{\vcytwo}{{\vc y}_2}

\newcommand{\cvcx}{\check{\vc x}}
\newcommand{\cvcy}{\check{\vc y}}
\newcommand{\cvcz}{\check{\vc z}}
\newcommand{\cvcxone}{\check{\vc x}_1}
\newcommand{\cvcxtwo}{\check{\vc x}_2}

\newcommand{\hvcx}{\widehat{\vc x}}
\newcommand{\hvcy}{\widehat{\vc y}}
\newcommand{\hvcz}{\widehat{\vc z}}
\newcommand{\hvckone}{\widehat{\vc k}_1}
\newcommand{\hvcktwo}{\widehat{\vc k}_2}
\newcommand{\hvcxone}{\widehat{\vc x}_1}
\newcommand{\hvcxtwo}{\widehat{\vc x}_2}

\newcommand{\lvca}{{\lvc a}}
\newcommand{\lvcb}{{\lvc b}}
\newcommand{\lvcc}{{\lvc c}}
\newcommand{\lvck}{{\lvc k}}
\newcommand{\lvcx}{{\lvc x}}
\newcommand{\lvcy}{{\lvc y}}
\newcommand{\lvcz}{{\lvc z}}

\newcommand{\lvckone}{{\lvc k}_1}
\newcommand{\lvcktwo}{{\lvc k}_2}

\newcommand{\lvcxi}  {{\lvc x}_i}
\newcommand{\lvcxone}{{\lvc x}_1}
\newcommand{\lvcxtwo}{{\lvc x}_2}

\newcommand{\lvcyone}{{y}_1}
\newcommand{\lvcytwo}{{y}_2}

\newcommand{\clvcxone}{\check{x}_1}
\newcommand{\clvcxtwo}{\check{x}_2}

\newcommand{\hlvckone}{\widehat{k}_1}
\newcommand{\hlvcktwo}{\widehat{k}_2}
\newcommand{\hlvcxone}{\widehat{x}_1}
\newcommand{\hlvcxtwo}{\widehat{x}_2}

\newcommand{\rvcc}{{\vc C}}
\newcommand{\rvck}{{\vc K}}

\newcommand{\rvcx}{{\vc X}}
\newcommand{\ovrvcx}{\overline{\vc X}}

\newcommand{\rvcy}{{\vc Y}}
\newcommand{\ovrvcy}{\overline{\vc Y}}

\newcommand{\rvcz}{{\vc Z}}
\newcommand{\rvccone}{{\vc C}_1}
\newcommand{\rvcctwo}{{\vc C}_2}
\newcommand{\rvckone}{{\vc K}_1}
\newcommand{\rvcktwo}{{\vc K}_2}

\newcommand{\rvcxone}{{\vc X}_1}
\newcommand{\rvcxtwo}{{\vc X}_2}
\newcommand{\rvcyone}{{\vc Y}_1}
\newcommand{\rvcytwo}{{\vc Y}_2}
\newcommand{\hrvcxone}{\widehat{\vc X}_1}
\newcommand{\hrvcxtwo}{\widehat{\vc X}_2}

\newcommand{\lrvcc}{{\lvc C}}
\newcommand{\lrvck}{{\lvc K}}
\newcommand{\lrvcx}{{\lvc X}}
\newcommand{\lrvcy}{{\lvc Y}}
\newcommand{\lrvcz}{{\lvc Z}}

\newcommand{\lovrvcx}{\overline{\lvc X}}
\newcommand{\lovrvcy}{\overline{\lvc Y}}
\newcommand{\lovrvcz}{\overline{\lvc Z}}

\newcommand{\lrvcxi  }{{\lvc X}_i}
\newcommand{\lrvckone}{{\lvc K}_1}
\newcommand{\lrvcktwo}{{\lvc K}_2}
\newcommand{\lrvcxone}{{\lvc X}_1}
\newcommand{\lrvcxtwo}{{\lvc X}_2}
\newcommand{\lrvcyone}{{\lvc Y}_1}
\newcommand{\lrvcytwo}{{\lvc Y}_2}
\newcommand{\rvcci}{{\vc C}_i}
\newcommand{\rvcki}{{\vc K}_i}
\newcommand{\rvcxi}{{\vc X}_i}
\newcommand{\rvcyi}{{\vc Y}_i}
\newcommand{\hrvcxi}{\widehat{\vc X}_i}
\newcommand{\vcki}{{\vc k}_i}
\newcommand{\vcsi}{{\vc s}_i}
\newcommand{\vcti}{{\vc t}_i}
\newcommand{\vcvi}{{\vc v}_i}
\newcommand{\vcwi}{{\vc w}_i}
\newcommand{\vcxi}{{\vc x}_i}
\newcommand{\vcyi}{{\vc y}_i}

\newcommand{\vcs}{{\vc s}}
\newcommand{\vct}{{\vc t}}
\newcommand{\vcv}{{\vc v}}
\newcommand{\vcw}{{\vc w}}
%
%


%
\newenvironment{indention}[1]{\par
\addtolength{\leftskip}{#1}\begingroup}{\endgroup\par}
%
\newcommand{\namelistlabel}[1]{\mbox{#1}\hfill} 
\newenvironment{namelist}[1]{%
\begin{list}{}
{\let\makelabel\namelistlabel
\settowidth{\labelwidth}{#1}
\setlength{\leftmargin}{1.1\labelwidth}}
}{%
\end{list}}
%
%
\newcommand{\bfig}{\begin{figure}[t]}
\newcommand{\efig}{\end{figure}}
\setcounter{page}{1}

\newtheorem{theorem}{Theorem}

\newcommand{\ExP}{\mbox{\rm e}}
\newcommand{\Ep}{\mbox{\rm e}}

\newcommand{\Exp}{\exp
}
\newcommand{\idenc}{{\varphi}_n}
\newcommand{\resenc}{
{\varphi}_n}
\newcommand{\ID}{\mbox{\scriptsize ID}}
\newcommand{\TR}{\mbox{\scriptsize TR}}
\newcommand{\Av}{\mbox{\sf E}}

\newcommand{\Vl}{|}
\newcommand{\Ag}{(R,P_{X^n}|W^n)}
\newcommand{\Agv}[1]{({#1},P_{X^n}|W^n)}
\newcommand{\Avw}[1]{({#1}|W^n)}

\newcommand{\Jd}{X^nY^n}
\newcommand{\IdR}{r_n}

\newcommand{\Index}{{n,i}}

\newcommand{\cid}{C_{\mbox{\scriptsize ID}}}
\newcommand{\cida}{C_{\mbox{{\scriptsize ID,a}}}}
\newcommand{\rmOH}{\empty
}

\newcommand{\NoizeVar}{\sigma^2}

\newcommand{\GN}{
\frac{{\rm e}^{-\frac{(y-x)^2}{2\NoizeVar}}}
{\sqrt{2\pi {\NoizeVar}}}}

\newcommand{\ExpF}{E}          
\newcommand{\ExpFb}{\wt{E}} 
\newcommand{\oNe}{\rm I}
\newcommand{\tWo}{\rm II}
\newcommand{\sMn}{\nu}
\newcommand{\NuNG}{\upsilon_n(\gamma)}


\section{\normalsize Introduciton }
\label{sec:intro}

The problem of statistical inference in the 
frame work of multiterminal distributed 
source coding was posed by Berger \cite{berger:Conf79}. 
This problem provides an interesting relationship between 
information theory and statistics.

After the problem presentation by Berger \cite{berger:Conf79}, 
the multiterminal hypothesis testing problem has intensively be 
investigated so far in the literature of multiterminal 
information theory. Some important partial solutions to 
this problem have been obtained by those researches 
\cite{ahlswede:86},
\cite{han:87},
\cite{han:89},
\cite{shalaby:91},
\cite{shalaby:94}.
However, for the multiterminal hypothesis testing problem, 
solutions to several important cases of the problem 
are still unknown. In the invited paper by Han and Amari \cite{han:98}
the researches on the statistical inferences under multiterminal 
date compression are surveyed.

In this study, we consider a communication system in which data generated at two points with correlation is separately encoded at each point and sent to an information processing  center. At the information processing center, a simple hypothesis test is 
performed for the simultaneous distribution of the data generated at the two points.  In the information processing center a  side information having some correlation 
with the correlated sources is also available for 
the hypothesis testing.  As a special case of the above communication system, we consider the case where one 
of the two distributed encoders is not available.
We call this case is one side data compression 
case. Derived from this name, we shall call the general 
case two sides data compression case.  

%
Recently we have some significant progress  
on the case where one of the two distributed encoders is 
an identity map.

On this subject we have some recent works  
\cite{DBLP:conf/isit/Kochman24}, 
\cite{DBLP:journals/corr/abs-2409-14148},
\cite{DBLP:journals/corr/abs-2608-23465},
\cite{DBLP:journals/corr/abs-2608-24403}.
Specifically, in \cite{DBLP:journals/corr/abs-2608-23465}, 
Wen and Gohari gave new classes of hypothesis testing 
where their upper bound is tight. Those class 
include the hypothesis testing against dependence.  
Independent of their work,  Wu and Watanabe 
\cite{DBLP:journals/corr/abs-2608-24403} 
determined the optimal power exponent 
for the hypothesis testing against dependence 
in a method quite different of that of
Wen et. al \cite{DBLP:journals/corr/abs-2608-23465}.  
The author has also been researching upper 
bounds the optimum power exponent under the transmission 
rate constraint for the past seven years. Those works 
are found in 
\cite{oohamaIeiceTecRep:19a}, 
\cite{oohamaSITA21}, 
\cite{oohamaIeiceTecRep:25}. Specifically, regarding 
the results previously presented 
at IEICE research meeting in March 2019 
\cite{oohamaIeiceTecRep:19a}, we evaluated a tightness 
of this bound to have found that this upper bound 
is extremely tight. 

In this paper we explicitly derive a new our bound 
of the region indicating the trade-off between the 
two rate constraints and the power exponent.  

\newcommand{\zzzOO}{
We further derive a new bound on 
upper bounds the optimal power exponent 
under the transmission rate constraint. 
This bound seems to improve the bound obtained by 
Wen and Gohari \cite{DBLP:journals/corr/abs-2608-24403}.
}

\section{\normalsize Problem Statement and Previous Results}
\label{sec:clsOne}

\subsection{\small Distributed  
Hypothesis Testing Problem}

Let ${\cal X}$, ${\cal Y},$ and ${\cal Z}$ 
be finite sets and let $(X,Y,Z)$ 
be a triple of three correlated random variables taking values 
in the direct product ${\cal X}\times {\cal Y}\times {\cal Z}$ 
of ${\cal X}$, ${\cal Y}$ and 
${\cal Z}$. 
Let ${\cal P}({\cal X}\times {\cal Y}\times {\cal Z})$ 
denote a set of all probability distribution on 
${\cal X}\times {\cal Y}\times {\cal Z}$. 
Let 
$p_{XYZ}=\left\{p_{XYZ}(x,y)\right\}_{(x,y,z) 
\in {\cal X} \times {\cal Y} \times {\cal Z}}$ 
$\in {\cal P}({\cal X}\times {\cal Y}
\times {\cal Z})$ denote a probability 
distribution of $(X,Y,Z)$. 
Let $\left\{(X_{t},Y_{t},Z_{t})\right\}_{t=1}^{\infty}$ be a stationary 
discrete memoryless source specified with 
$({X},{Y},Z)$. In the simple hypothesis testing problem, we consider  
the random pair $(\overline{X},\overline{Y}) 
\in {\cal X} \times {\cal Y}$ and its distribution 
$p_{\overline{X}\,\overline{Y}}
=\left\{p_{\overline{X}\,\overline{Y}}(x,y)\right\}_{(x,y)
\in {\cal X} \times {\cal Y}}$ $\in {\cal P}({\cal X}\times {\cal Y})$
as the alternative hypothesis. The quantity 
$\left\{(\overline{X}_{t}, \overline{Y}_{t}, \overline{Z}_{t})
\right\}_{t=1}^{\infty}$ 
stands for the SDMS specified with $(\overline{X},
\overline{Y},
\overline{Z})$.

\newcommand{\Xss}{
Let $X$C$Y$ be two random variables taking values in the finite sets 
${\cal X}$ and ${\cal Y}$, respectively. Let 
$
p_{XY}=\{p_{XY}(x,$ $y)\}_{(x,y)\times {\cal X}\times {\cal Y}} 
$
denote the joint distribution of $(X,Y)$. Let 
$$
({\rvcx},{\rvcy}) \defeq (X_1,Y_1), \cdots, (X_n,Y_n)
$$
be a pair of two source outputs from the stationary discrete 
memoryless source (SDMS) specified with $(X,Y)$. 
We also consider the SDMS specified with $(\overline{X},\overline{Y})$. 
The random pair has the probability distribution 
$p_{\overline{X}\,\overline{Y}}$. 
Similar notations are used for $(\overline{X},\overline{Y})$. 
}

The framework of multiterminal hypothesis testing is shown 
in Fig. \ref{fig:MultiStatOne}. A pair of two correlated data sequence 
$$
({\vcx}, {\vcy}, {\vcz})
\defeq (x_1,y_1,z_1), \cdots, (x_n,y_n,z_n)
$$
is emitted from an unknown SDMS, which is $(X,Y,Z)$ or 
$(\overline{X},
  \overline{Y},
  \overline{Z})$. 
We have the two separate 
locations A and B. The components ${\vcx}$ and ${\vcy}$ of 
$({\vcx}, {\vcy})$ are observed at the locations A and B, respectively. 
The two source outputs ${\vcx}$ and ${\vcy}$ are separately 
encoded at A and B, respectively. Those two encoded data 
are sent to the information processing center C, where we have some 
statistical inference on the unknown SDMS. Formally, 
the data ${\vcx}$ observed at A is encoded to $\varphi_1^{(n)}({\vcx})$
by the map $\varphi_1^{(n)}:{\cal X}^n \to {\cal M}_1$. 
The data ${\vcy}$ observed at B is encoded to $\varphi_2^{(n)}({\vcy})$
by the map $\varphi_2^{(n)}:{\cal Y}^n \to {\cal M}_2$.
The maps $\varphi_i^{(n)},i=1,2$ satisfy the rate constraint
\beq
\frac{1}{n}\log ||\varphi_i^{(n)}|| \leq R_i,i=1,2,
\label{eqn:ZsssP} 
\eeq
where $||\varphi_i^{(n)}||$ is the range of the cardinality 
$|{\cal M}_i|$ of $\varphi_i^{(n)}$. Let ${\rm H}_0$ be 
the null hypothesis and let 
    ${\rm H}_1$ be the alternative hypothesis.
At the center C, based on 
$(\varphi_1^{(n)}({\vcx}),$ 
$\varphi_2^{(n)}({\vcy}),{\vcz})$, the 
simple hypothesis testing 
$
{\rm H}_0: p_{XYZ},\:
{\rm H}_1: p_{\overline{X}\,\overline{Y}\,\overline{Z}}
$
is performed. Formally, at C, the decision function 
$\psi^{(n)}: {\cal S}_1 \times {\cal S}_2 \times {\cal Z}^n 
\to \{0,1\}$
observes $(\varphi^{(n)}_1(\vcx),\varphi^{(n)}_2(\vcy), \vcz)$ 
to output $b \in \{0,1\}$ in the following manner:
\begin{align*}
\psi^{(n)}(\varphi^{(n)}_1(\vcx),\varphi^{(n)}_2(\vcy),\vcz)
=
\left\{
\ba{l}
0,\mbox{ if }{\rm H}_0 \mbox{ is accepted,} 
\\
1,\mbox{ if }{\rm H}_0 \mbox{ is rejected.} 
\ea
\right.
\end{align*}
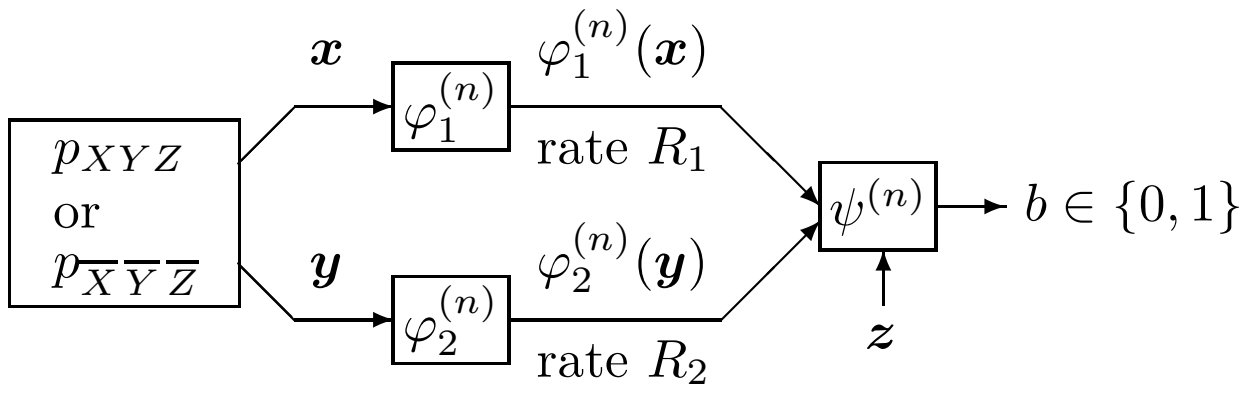
\begin{figure}[t]
\setlength{\unitlength}{0.94mm}

\begin{picture}(84,35)(2,4)

\put(3,14){\framebox(16,13)}
\put(6,24){$p_{XYZ}$}
\put(6,19.5){or}
\put(6,16){$p_{\overline{X}\,
               \overline{Y}\,
               \overline{Z}}$}

\put(19,24){\line(1,1){4}}
\put(19,17){\line(1,-1){4}}

\put(24,31){${{\vcx}}$}
\put(23,28){\vector(1,0){7}}
\put(24,16){${{\vcy}}$}
\put(23,13){\vector(1,0){7}}

\put(30,25){\framebox(8,6){$\varphi_1^{(n)}$}}
\put(40,31){$\varphi_1^{(n)}({{\vcx}})$}
\put(40,24){rate $R_1$}
\put(30,10){\framebox(8,6){$\varphi_2^{(n)}$}}

\put(38,28){\line(1,0){15}} 
\put(38,13){\line(1,0){15}}

\put(40,16){$\varphi_2^{(n)}({{\vcy}})$}
\put(40,9){rate $R_2$}

\put(53,28){\vector(1,-1){7}}

\put(53,13){\vector(1,1){7}}

\put(60,18){\framebox(8,6){$\psi^{(n)}$}}

\put(63.1,11){$\vcz$}
\put(64.4,14){\vector(0,1){4}}


\put(68,21){\vector(1,0){5}}
\put(73,20){ $b\in \{ 0,1 \}$ }
\end{picture}

\vspace*{-3mm}
\caption{
Hypothesis testing under multiterminal data compression 
}
\label{fig:MultiStatOne}
\vspace*{-5mm}
\end{figure}
The acceptance region denoted by ${\cal A}_n$ is a set of all  
$({\vcx},{\vcy},{\vcz})\in {\cal X}^n\times {\cal Y}^n$ for which 
${\rm H}_0$ is accepted at C. Using 
$(\varphi_1^{(n)},\varphi_2^{(n)},\psi^{(n)})$, ${\cal A}_n$ 
is expressed as  
\begin{align*}
{\cal A}_n=&\{({\vcx},{\vcy},{\vcz}) \in {\cal X}^n 
\times {\cal Y}^n \times {\cal Z}^n:
\\
&\quad\psi^{(n)}(\varphi_1^{(n)}({\vcx}),
                 \varphi_2^{(n)}({\vcy}),{\vcz})=0\}.
\end{align*}
Set $\alpha_n \defeq p_{XYZ}^n({\cal A}_n^{\rm c})$ 
and $\beta_n \defeq  p_{\overline{X}
                      \,\overline{Y}
                      \,\overline{Z}}^n({\cal A}_n)$.
In the ordinary simple hypothesis testing, 
for given $\varepsilon \in (0,1)$, we wish to 
make $\beta_n$ as small as possible under 
$\alpha_n \leq \varepsilon$. 
In the multiterminal hypothesis testing problem set-up, 
in addition to the constraint $\alpha_n \leq \varepsilon$, 
we must take the rate constraint $(R_1,R_2)$ given 
by (\ref{eqn:ZsssP}) into account. 
Let ${\cal A}_n^{*}$ denote 
the optimal acceptance region which minimize 
$\beta_n=p_{\overline{X}\,\overline{Y}}^n({\cal A}_n)$ 
under $\alpha_n \leq \varepsilon$.
Set 
$$
\beta^{\ast}_n=\beta^{\ast}_n
(\varphi_1^{(n)},
 \varphi_2^{(n)},\varepsilon)
\defeq p_{\overline{X}
        \,\overline{Y} 
        \,\overline{Z}}^n({\cal A}_n^{\ast}).
$$
Furthermore, set
\begin{align*}
&\beta_{n}^{*}(R_1,R_2,\varepsilon|p_{XYZ},
p_{\overline{X}\,\overline{Y} \,\overline{Z}})
\\
&
\defeq \min_{(
\varphi_1^{(n)},
\varphi_2^{(n)})}\Biggl\{ 
\beta_n^{\ast}(\varphi_1^{(n)},\varphi_2^{(n)},\varepsilon):
\\
&\qquad \qquad \qquad 
\frac{1}{n}\log||\varphi_i^{(n)}||\leq R_i,i=1,2\Biggr\},
\\
&{\ExpF}_n^{*}(R_1,R_2,\varepsilon|p_{XYZ},
p_{  \overline{X}
   \,\overline{Y} \,\overline{Z}})
\\
&\defeq \left(\frac{-1}{n}\right)
\log \beta^{*}_{n}(R_1,R_2,\varepsilon|p_{XYZ},
p_{\overline{X}\,\overline{Y}
 \,\overline{Z}}).
\end{align*}
We set 
\begin{align*}
& {\ExpF}^{*}(R_1,R_2,\vep
|p_{XY},p_{\overline{X}\,\overline{Y}\,\overline{Z}}) 
\\
&\defeq 
\limsup_{ n\to \infty} 
{\ExpF}_n^{*}(R_1,R_2,\varepsilon|p_{XYZ},
p_{\overline{X}\,\overline{Y}\,\overline{Z}}),
 \\
 &{\ExpF}^{*}(R_1,R_2|p_{XYZ},p_{\overline{X}\,
 \overline{Y}\,\overline{Z}}) 
\defeq 
\lim_{\varepsilon \downarrow 0} 
{\ExpF}^{*}(R_1,R_2,\varepsilon|p_{XY},
 p_{\overline{X}\,\overline{Y}}).
\end{align*}
For simplicity of notation we frequently omit the pair 
$(p_{XYZ},p_{\overline{X}
           \,\overline{Y} 
           \,\overline{Z}})$ in the 
above definitions to simply write
$\beta^{*}_{n}(R_1,R_2,\varepsilon)$ 
and ${\ExpF}^{*}_{n}(R_1,R_2,\varepsilon).$
Here we consider some simple case where 
$R_1 \geq \log |{\cal X}|$ and 
$R_2 \geq \log |{\cal Y}|$. 
In this case we can choose $\varphi_i^{(n)},i=1,2$ 
such that those are the identity maps. Then 
$
\beta^{\ast}_n=\beta^{\ast}_n(R_1,R_2,\varepsilon)
$
does not depend on $(R_1,R_2)$. We denote this quantity by 
$
\beta^{\ast}_n(\varepsilon)$. 
By the Stein's lemma \cite{chernoff:52},  
we have that 
$$
{\ExpF}^{\ast}(\varepsilon)\defeq 
\lim_{n\to \infty} \left(-\frac{1}{n}\right)
\log \beta_n^{\ast}(\varepsilon)
$$
exists and for any $\varepsilon\in (0,1)$, 
$$
{\ExpF}^{\ast}(\varepsilon)=D(p_{XYZ}||
p_{\overline{X}\,\overline{Y}
 \,\overline{Z}}). 
$$ 
Our aim is to find explicit characterizations 
of the optimal power exponents 
${\ExpF}^{*}(R_1,R_2,\varepsilon), \varepsilon \in (0,1)$ 
and ${\ExpF}^{*}(R_1,R_2)$
for the case where $R_1 \leq \log |{\cal X}|$
and $R_2 \leq \log |{\cal Y}|$. 
\newcommand{\OmiTT}{
This problem posed by Berger \cite{berger:Conf79} for about 
forty years ago provides an interesting relationship between 
information theory and statistics.

After the problem presentation by Berger \cite{berger:Conf79}, 
the multiterminal hypothesis testing problem has intensively 
be investigated so far in the literature of multiterminal 
information theory. Some important partial solutions to 
this problem have been obtained by those researches 
\cite{ahlswede:86},
\cite{han:87},
\cite{han:89},
\cite{shalaby:91},
\cite{shalaby:94}.
However, for the multiterminal hypothesis testing problem, 
solutions to several important cases of the problem are still 
unknown. In the invited paper by Han and Amari \cite{han:98}
the researches on the statistical inferences under multiterminal 
date compression are surveyed.

In this paper, we consider the hypothesis testing problem based 
on output data from  two distributed encoders. We deal with 
the case where one of the two distributed encoders is an identity map. 
In this case we explicitly derive an upper bound of the optimum 
power exponent. This upper bound 
together with some analytical arguments yields the converse coding 
theorem for the multiterminal zero rate hypothesis testing problem. 
}

We next define some quantities related to 
${\ExpF}^{*}(R_1,$ $R_2,\varepsilon)$ 
and ${\ExpF}^{*}(R_1,R_2)$. 
Define the function ${\ExpF}_n^{\star}(R_1,R_2$ $|p_{XYZ},
p_{\overline{X}\,\overline{Y} \,\overline{Z}})$ by
\begin{align*}
&{\ExpF}_n^{\star}(R_1,R_2|p_{XYZ},
p_{\overline{X}\,\overline{Y} \,\overline{Z}})
\defeq 
\max_{(\varphi_1^{(n)},\varphi_2^{(n)})}1
\\
&\times 
\left\{ \frac{1}{n} 
D(p_{\varphi_1^{(n)}({\lrvcx})
     \varphi_2^{(n)}({\lrvcy})
                     \lrvcz}||
p_{\varphi_1^{(n)}({\lovrvcx})
   \varphi_2^{(n)}({\lovrvcy})
   \lovrvcz}):
\right.
\\
& \qquad \left. \frac{1}{n} \log ||\varphi_i^{(n)}||
\leq R_i,i=1,2 \right\}. 
\end{align*}
For simplicity of notation, we omit the pair 
$(p_{XYZ}, $ $p_{\overline{X}
            \,\overline{Y} 
            \,\overline{Z}})$ in the 
above definition to simply write 
${\ExpF}_{n}^{\star}(R_1,$ $R_2)$.
By time sharing we have that 
\begin{align}
& {\ExpF}_{m+n}^{\star}\left(
\frac{m R_1 + n R_1^{\prime}}{m+n},
\frac{m R_2 + n R_2^{\prime}}{m+n} \right) 
\notag\\
& \geq \frac{n{\ExpF}_{m}^{\star}(R_1,R_2)
 +n{\ExpF}_{n}^{\star}(R_1^{\prime},R_2^{\prime})}{m+n}.
\label{eqn:Sdd0} 
\end{align}
Choosing $R_1=R_1^{\prime}$ and 
         $R_2=R_2^{\prime}$ in (\ref{eqn:Sdd0}), 
we have the following super-additive property: 
$$
(m+n){\ExpF}_{m+n}^{\star}(R_1,R_2)\geq
 m{\ExpF}_{m}^{\star}(R_1,R_2)
+n{\ExpF}_{n}^{\star}(R_1,R_2), 
$$
from which 
$$
{\ExpF}^{\star}(R_1,R_2)
\defeq \lim_{n\to\infty} {\ExpF}_n^{\star}(R_1,R_2)
$$
exists and we have
$
         {\ExpF}^{\star}(R_1,R_2)
=\sup_{n}{\ExpF}_n^{\star}(R_1,R_2).
$

Let $\overline{\vep}\defeq 1-\vep$. 
We have the following relation between 
${\ExpF}^{\star}(R_1,R_2)$ and 
${\ExpF}^{\ast}(R_1,R_2,\varepsilon)$:

\begin{Th}
\label{th:WkConv}
For any $\varepsilon \in (0,1)$ and 
any $p_{XYZ}$, 
    $p_{\overline{X}\,\overline{Y}
       \,\overline{Z}}$ 
$\in {\cal P}({\cal X}\times {\cal Y}
                      \times {\cal Z})$, 
\begin{align}
       {\ExpF}^{\star}(R_1,R_2) 
\leq {\ExpF}^{\ast}(R_1,R_2,\varepsilon)
\leq \frac{1}{\overline{\varepsilon}}
{\ExpF}^{\star}(R_1,R_2).
\label{eqn:EAstandEStar}
\end{align}
\end{Th}

{\it Proof:} We first prove 
the first inequality in (\ref{eqn:EAstandEStar}). 
Fix $n\in \mathbb{N}$. 
Application of Stein's lemma to 
$$
{\rm H}_0: p_{\varphi_1^{(n)}(\lrvcx)\varphi_2^{(n)}
(\lrvcy)\lrvcz},\quad 
{\rm H}_1: p_{\varphi_1^{(n)}(\lovrvcx)\varphi_2^{(n)}
(\lovrvcy)\lovrvcz},
$$
yields that 
\begin{align}
\lim_{k \to\infty }\left(\frac{-1}{kn}\right)
\log {\beta^{\ast}_{kn}(R_1,R_2,\varepsilon)}
\geq E_n^{\star}(R_1,R_2)
\end{align}
for every $\vep\in (0,1)$. Since 
we have that for $kn\leq m <(k+1)n$,
$$
\beta^{\ast}_{kn}(R_1,R_2,\varepsilon)
\leq 
\beta^{\ast}_{m}(R_1,R_2,\varepsilon)
\leq 
\beta^{\ast}_{(k+1)n}(R_1,R_2,\varepsilon),
$$
it follows that
$$
\limsup_{m\to\infty}
\left(-\frac{1}{m}\right)\log 
\beta^{\ast}_{m}(R_1,R_2,\varepsilon)
\geq E_n^{\star}(R_1,R_2)
$$
for every $\vep\in (0,1)$. Since $n$ was 
arbitrary, this proves the first inequality 
of (\ref{eqn:EAstandEStar}).
We next prove the second inequality. 
For any $(\varphi_1^{(n)},\varphi_2^{(n)})$ 
and ${\cal A}_n$, 
we have 
\begin{align}
&
D(p_{\varphi_1^{(n)}({\lrvcx})
     \varphi_2^{(n)}({\lrvcy})
                     \lrvcz}||
p_{\varphi_1^{(n)}({\lovrvcx})
   \varphi_2^{(n)}({\lovrvcy})
   \lovrvcz})  
\notag\\
&\geq D(\alpha_n||\overline{\beta_n})
 =\alpha_n \log \frac{\alpha_n}{\overline{\beta_n}}
 +\overline{\alpha_n}
  \log \frac{\overline{\alpha_n}}{\beta_n}
\notag\\
& \geq -h(\alpha_n) 
 + \overline{\alpha_n}\log \frac{1}{\beta_n}
 \geq -1 
 + \overline{\alpha_n}\log \frac{1}{\beta_n}.
\label{eqn:EstarEastB} 
\end{align}
Here $\alpha_n=p^n_{XYZ}({\cal A}^{\rm c}_n)$, 
     $\beta_n=p^n_{\overline{X}
                 \,\overline{Y}
                 \,\overline{Z}}({\cal A}_n)$.
We choose $(\varphi_1^{(n)},\varphi_2^{(n)})$ 
and ${\cal A}_n$ so that 
\begin{align}
& \frac{1}{n}\log ||\varphi_i^{(n)}||\leq R_i, i=1,2,
\notag\\
&\alpha_n \leq \vep, \:{\cal A}_n={\cal A}^*_n,\: 
\beta_n = \beta_n^{\ast}(R_1,R_2,\vep).
\label{eqn:EstarEastC}  
\end{align}
From (\ref{eqn:EstarEastB}) 
 and (\ref{eqn:EstarEastC}), we have
\begin{align}
& E_n^{\ast}(R_1,R_2,\vep)=
 \frac{1}{n}\log \frac{1}{\beta_n^{\ast}(R_1,R_2,\vep)}
\notag\\
& \leq \frac{1}{\overline{\vep}}
 \left[
\frac{1}{n}D(p_{\varphi_1^{(n)}({\lrvcx})
     \varphi_2^{(n)}({\lrvcy})
                     \lrvcz}||
p_{\varphi_1^{(n)}({\lovrvcx})
   \varphi_2^{(n)}({\lovrvcy})
   \lovrvcz})
+ \frac{1}{n}
 \right]
\notag\\ 
& \leq  \frac{1}{\overline{\vep}}\left[
E_n^{\star}(R_1,R_2)+\frac{1}{n} \right].
\label{EastEstarD}
\end{align}
By letting $n\to \infty$ in (\ref{EastEstarD}),
we have the second bound in 
(\ref{eqn:EAstandEStar}).               
\hfill \IEEEQED

We can show that the functions 
${\ExpF}^{\ast}(R_1,R_2,\varepsilon)$ 
and ${\ExpF}^{\star}(R_1,R_2)$ satisfy the following
properties: 
\begin{pr}\label{pr:prThetaZero} We assume that 
$D(p_{XY}||p_{\overline{X}\overline{Y}})<\infty$.
Under this assumption we have the following: 
\begin{itemize}
\item[a)] For $i=1,2$ and for fixed $R_{3-i}$, the quantities 
${\ExpF}^{\ast}(R_1,R_2,\varepsilon)$ 
and ${\ExpF}^{\star}(R_1,R_2)$ 
are monotone increasing function of $R_i\geq 0$. 
Furthermore, for any $R_1,R_2\geq 0$, we have 
\begin{align*}
{\ExpF}^{\ast}(R_1,R_2,\varepsilon), 
{\ExpF}^{\star}(R_1,R_2)
\leq D(p_{XYZ}||p_{\overline{X}\,
                   \overline{Y}\,
                   \overline{Z}}).  
\end{align*} 
\item[b)] For any $R_i>0,i=1,2$, and any $\tau$ 
satisfying $\tau \in (0,$ $(1/4)\min\{R_1^2,R_2^2\})$, 
we have
\begin{align*} 
 0& \leq {\ExpF}^{\ast}(R_1+\tau,R_2+\tau,\varepsilon)
       - {\ExpF}^{\ast}(R_1,R_2,\varepsilon)
\\
  & \leq \sqrt{\tau}D(p_{XYZ}||
p_{\overline{X}\,\overline{Y}
 \,\overline{Z}}), 
\\
0&\leq  {\ExpF}^{\star}(R_1+\tau,R_2+\tau)
- {\ExpF}^{\star}(R_1,R_2)
\\
 &\leq \sqrt{\tau}D(p_{XYZ}||p_{\overline{X}
                              \,\overline{Y}
                              \,\overline{Z}}). 
\end{align*} 
\item[c)] For any $R_i,R_i^{\prime}>0,i=1,2,$ 
and any $\lambda \in [0,1]$, we have
\begin{align*} 
& {\ExpF}^{\ast}(
\lambda  R_1+ \overline{\lambda} R_1^{\prime},
\lambda  R_2+ \overline{\lambda} R_2^{\prime},
\epsilon)
\\
&\geq      \lambda  {\ExpF}^{\ast}(R_1,R_2,\epsilon)
+\overline{\lambda} {\ExpF}^{\ast}(R_1^{\prime},
                                  R_2^{\prime},\epsilon),
\\
& {\ExpF}^{\star}
(\lambda R_1 +\overline{\lambda} R_1^{\prime},
 \lambda R_2 +\overline{\lambda} R_2^{\prime})
\\ 
&\geq       \lambda  {\ExpF}^{\star}(R_1,R_2)
+\overline{\lambda} {\ExpF}^{\star}
(R_1^{\prime},R_2^{\prime}).
\end{align*}
\end{itemize}
\end{pr}

\section{\normalsize Main Results}

\begin{figure}[t]
\bc
\includegraphics[width=6.4
cm]{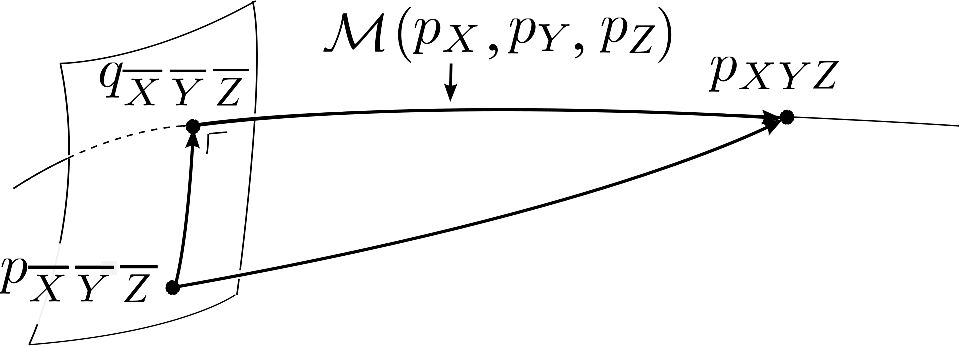}
\ec

\vspace*{-1mm}
\caption{
Pythagorean theorem.
}
\label{fig:PhthagoTh}
\vspace*{-3mm}
\end{figure}

For $(p_{X},p_{Y},p_Z) \in {\cal P}({\cal X})
\times {\cal P}({\cal Y}) \times {\cal P}({\cal Z})$, 
set 
\begin{align*}
& {\cal M}(p_X,p_Y,p_Z)
\defeq \{
p_{\wt{X}\wt{Y}\wt{Z}} 
\in {\cal P}({\cal X}\times {\cal Y}
\times {\cal Z}):
\\
& \quad  {p}_{{ \wt{X}}}=p_{X}, 
   {p}_{{ \wt{Y}}}=p_{Y},
   {p}_{{ \wt{Z}}}=p_{Z}\}. 
\end{align*}
Define  
\begin{align*}
& D({\cal M}(p_X,p_Y,p_Z)||
p_{\overline{X}\,\overline{Y}\,\overline{Z}})
\\
& \defeq \min_{{p}_{\wt{X}\wt{Y}\wt{Z}}
\in {\cal M}(p_X,p_Y,p_Z)}
 D(p_{\wt{X}\wt{Y}\wt{Z}}||p_{\overline{X}
          \,\overline{Y}\,\overline{Z}}).
\end{align*}

The quantity 
$D({\cal M}(p_X,p_Y,p_Z)
|| p_{\overline{X}\,\overline{Y}
                  \,\overline{Z}})$
stands for the divergence between 
${\cal M}(p_X,p_Y,p_Z)$ 
and $p_{\overline{X}\,\overline{Y}\,\overline{Z}}$. 
Define the exponent function 
${\ExpF}_{\oNe}(p_X,p_Y,p_Z|
p_{\overline{X}
 \,\overline{Y}
 \,\overline{Z}})$
by
\begin{align*}
& {\ExpF}_{\oNe}(p_X,p_Y,p_Z|
p_{\overline{X}
 \,\overline{Y}
 \,\overline{Z}})
\defeq D({\cal M}(p_X,p_Y,p_Z)||
p_{\overline{X}
 \,\overline{Y}
 \,\overline{Z}}).
\end{align*} 
When the quantity $(p_X,p_Y,p_Z|
p_{\overline{X}
 \,\overline{Y}
 \,\overline{Z}})$ 
in the above definition is obvious from the context, 
we sometimes omit this quantity to simply write 
${\ExpF}_{\oNe}$. The quantity ${\ExpF}_{\oNe}
={\ExpF}_{\oNe}
(p_X, p_Y, p_Z|p_{\overline{X}
                \,\overline{Y} 
                \,\overline{Z}})$ 
has several interesting information 
geometrical properties. Those properties 
are discussed 
in \cite{han:98} and \cite{amari:89}. 
In later argument we will realize that some 
information geometrical property the quantity 
${\ExpF}_{\oNe}$ has plays an important role 
in deriving an upper bound of 
${\ExpF}^{\ast}(R_1,R_2,\varepsilon)$. 

\subsection{\small Key Proposition}

In this subsection we provide a key proposition, 
which plays the most important role in establishing 
the converse coding theorem. We first provide 
some preliminaries for describing the proposition. 

The quantity ${\ExpF}_{\oNe}(p_X,p_Y,p_Z|
p_{\overline{X}
 \,\overline{Y}
 \,\overline{Z}})$ 
has several interesting information geometrical 
properties. 
Those properties are presented by \cite{han:98} 
and \cite{amari:89}. We first observe 
one of those properties, which includes a quantity 
important to describe the key proposition. Let 
$q_{\overline{X}\,\overline{Y} \,\overline{Z}}$ 
be the unique 
probability distribution 
which attains the minimum defining 
${\ExpF}_{\oNe}(p_X,p_Y,p_Z|p_{\overline{X}
                            \,\overline{Y} 
                            \,\overline{Z}})$. 
That is 
\begin{align*}
& \min_{{p}_{ \wt{X}\wt{Y}\wt{Z}}
\in {\cal M}(p_X,p_Y,p_Z)}
 D(p_{\wt{X}\wt{Y}\wt{Z}}||
 p_{\overline{X}
  \,\overline{Y}
  \,\overline{Z}})
\\
& =D(q_{\overline{X}
    \,\overline{Y}
    \,\overline{Z}}||
   p_{\overline{X}
    \,\overline{Y}
    \,\overline{Z}}).
\end{align*}
Then we have the following result.
\begin{pr}[Pythagorean theorem]\label{pr:PrPytha}
We have the following.
\begin{align*}
& D(p_{XYZ}||
p_{\overline{X}
 \,\overline{Y}
 \,\overline{Z}}
)
=
D(p_{XYZ}||
q_{\overline{X}
 \,\overline{Y}
 \,\overline{Z}}) &
\\
& \qquad + 
D(q_{\overline{X}
   \,\overline{Y}
   \,\overline{Z}}|| 
  p_{\overline{X}
   \,\overline{Y}
   \,\overline{Z}}). 
\end{align*}
\end{pr}

Pythagoras theorem is shown 
in Fig. \ref{fig:PhthagoTh}. 
The optimal distribution 
$
q_{\overline{X}\,\overline{Y}\,\overline{Z}}
$
attaining $D({\cal M}(p_X,p_Y,p_Z)||
p_{\overline{X}\,\overline{Y}\,\overline{Z}})$ 
can be regard as a projection of 
$p_{\overline{X}\,\overline{Y}\,\overline{Z}}$ on 
to  ${\cal M}(p_X,p_Y,p_Z)$. If we wish to 
use a notation having this meaning, we write  
$q_{\overline{X}\,\overline{Y}\,\overline{Z}}$ 
as   
$
q_{\overline{X}\,\overline{Y}\,\overline{Z}}
=\widehat{p}^{{\cal M}(p_X,p_Y,p_Z)}_{
\overline{X}\,\overline{Y}\,\overline{Z}}.
$
We set 
\begin{align*}
{{\ExpF}}_{\tWo}^{\ast}(R_1,R_2,\varepsilon)
\defeq &
{{\ExpF}}^{\ast}(R_1,R_2,\varepsilon|p_{XYZ},
q_{\overline{X}
 \,\overline{Y}
 \,\overline{Z}}), 
\\
{{\ExpF}}_{\tWo}^{\ast}(R_1,R_2)
\defeq &
\lim_{\varepsilon \downarrow 0}
{\ExpF}^{*}(R_1,R_2,\varepsilon).
\end{align*}
On the relationships between  
          ${{\ExpF}}^{\ast}(R_1,R_2,\varepsilon)$ 
and ${{\ExpF}}_{\tWo}^{\ast}(R_1,$ $R_2,\varepsilon)$, 
we have the following proposition, which is a powerful 
tool for finding explicit characterizations of 
${\ExpF}^{\ast}(R_1,R_2,\varepsilon)$. 
\begin{pro}\label{pro:proTheta}
For any $R_1,R_2\geq 0$, $\varepsilon \in (0,1)$,  
and $\tau \in (0,\min\{   \varepsilon,
                       1-{\varepsilon}\})$, 
\begin{align*}
 &{\ExpF}_{\oNe} +{{\ExpF}}_{\tWo}^{\ast}(R_1,R_2,\varepsilon-\tau)
\\ 
& \leq {\ExpF}^{\ast}(R_1,R_2,\varepsilon) 
  \leq {\ExpF}_{\oNe} +{{\ExpF}}_{\tWo}^{\ast}(R_1,R_2,\varepsilon+\tau).
\end{align*}
Specifically, for 
any $R_1, R_2 \geq 0$, we have
$
{\ExpF}^{\ast}(R_1,R_2)={\ExpF}_{\oNe} + {{\ExpF}}_{\tWo}^{\ast}(R_1,R_2). 
$ 
\end{pro}

\begin{figure}[t]
\setlength{\unitlength}{0.94mm}

\begin{picture}(84,35)(3,4)

\put(3,14){\framebox(16,13)}
\put(6,24){$p_{XYZ}$}
\put(6,19.5){or}
\put(6,16){$q_{\overline{X}\,
               \overline{Y}\,
               \overline{Z}}$}

\put(19,24){\line(1,1){4}}
\put(19,17){\line(1,-1){4}}

\put(24,31){${{\vcx}}$}
\put(23,28){\vector(1,0){7}}
\put(24,16){${{\vcy}}$}
\put(23,13){\vector(1,0){7}}

\put(30,25){\framebox(8,6){$\varphi_1^{(n)}$}}
\put(40,31){$\varphi_1^{(n)}({{\vcx}})$}
\put(40,24){rate $R_1$}
\put(30,10){\framebox(8,6){$\varphi_2^{(n)}$}}

\put(38,28){\line(1,0){15}} 
\put(38,13){\line(1,0){15}}

\put(40,16){$\varphi_2^{(n)}({{\vcy}})$}
\put(40,9){rate $R_2$}

\put(53,28){\vector(1,-1){7}}

\put(53,13){\vector(1,1){7}}

\put(60,18){\framebox(8,6){$\psi^{(n)}$}}

\put(63.1,11){$\vcz$}
\put(64.4,14){\vector(0,1){4}}


\put(68,21){\vector(1,0){5}}
\put(73,20){ $b\in \{ 0,1 \}$ }
\end{picture}

\vspace*{-3mm}
\caption{
Multiterminal 
hypothesis testing problem.
}
\label{fig:MultiStatTwo}
\vspace*{-4mm}
\end{figure}
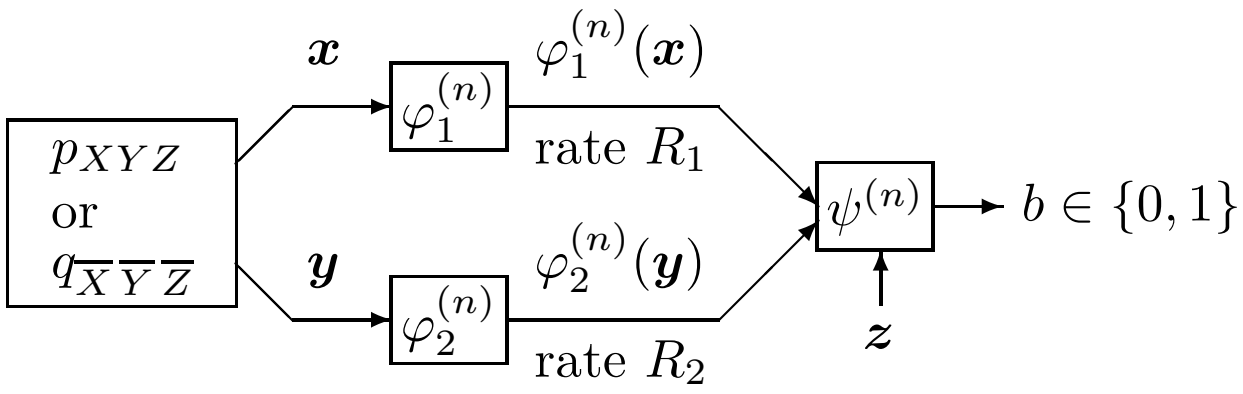

Based on this proposition, we deal with the multiterminal hypothesis 
testing problem shown in Fig. \ref{fig:MultiStatTwo}.

\newcommand{\DEXXX}{
The data $x^{n}$ obtained at A is encoded to 
$\varphi^{(n)}(x^{n})$ by the encoder function  
$\varphi^{(n)}:$ ${\cal X}^n \to {\cal S}$.
The quantity $\varphi^{(n)}(x^{n})$ 
is sent to the information processing center C.
The data ${\vcy}$ obtained at B is sent to C without 
encoding. At C, based on $(\varphi^{(n)}({\vcx}),{\vcy})$, 
the simple hypothesis testing 
$
{\rm H}_0: p_{XY},\:
{\rm H}_1: p_{\overline{X}\,\overline{Y}}
$
is performed. Formally, for the input $(\varphi^{(n)}(x^{n}),y^{n})$,
the decision function 
$
\psi^{(n)}:{\cal S} \times {\cal Y}^n \to \{0,1\}
$
outputs $b \in \{0,1\}$ in the following manner:  
\begin{align*}
\psi^{(n)}(\varphi^{(n)}({\vcx}),{\vcy})=
\left\{
\ba{l}
0,\mbox{ if }{\rm H}_0 \mbox{ is accepted,} 
\\
1,\mbox{ if }{\rm H}_0 \mbox{ is rejected.} 
\ea
\right.
\end{align*}
Using $(\varphi^{(n)}, \psi^{(n)})$, 
the acceptance region ${\cal A}_n$ 
is expressed as 
\begin{align*}
{\cal A}_n=&\{({\vcx},{\vcy})\in {\cal X}^n 
\times {\cal Y}^n:
\psi^{(n)}(\varphi^{(n)}({\vcx}),{\vcy})=0\}.
\end{align*}
}

\newcommand{\ZSDD}{
For given $\varepsilon \in (0,1)$, we wish to 
make $\tilde{\beta}_n \defeq 
q_{\overline{X}\,\overline{Y}}^n({\cal A}_n)$
as small as possible under 
$\alpha_n=p_{XY}^n({\cal A}_n^{\rm c})$ 
$\leq \varepsilon $ and $(1/n)\log ||\varphi^{(n)}||\leq R$. 
To examine an asymptotic behavior of 
the optimal value of $\tilde{\beta}_n$ under those constraints 
we define the following quantities:
\begin{align*}
\tilde{\beta}_n(\varphi^{(n)},\varepsilon)
&\defeq \min_{{\cal A}_n}
\{\tilde{\beta}_n
=q_{\overline{X}\,\overline{Y}}^n({\cal A}_n): 
\alpha_n=p_{XY}^n({\cal A}_n^{\rm c})\leq\varepsilon\}, 
\\
\tilde{\beta}_{n}^{*}(R,\varepsilon)
&\defeq \min_{\varphi{^(n)}}\left\{ 
\tilde{\beta}_n(\varphi^{(n)},\varepsilon): 
\frac{1}{n}\log||\varphi^{(n)}||\leq R \right\},
\\
{{\ExpF}}_{\tWo, {\it n}}^{*}(R,\varepsilon)&=\left(\frac{-1}{n}\right)
\log \tilde{\beta}^{*}_{n}(R,\varepsilon).
\end{align*}
By time sharing we have that 
\begin{align}
& {{\ExpF}}_{\tWo}_{m+n}^{*}
\left(\frac{m R + n R^{\prime}}{m+n},\varepsilon \right) 
\geq \frac{
   m {{\ExpF}}_{\tWo}_{m}^{*}(R,\varepsilon)
  +n {{\ExpF}}_{\tWo}_{n}^{*}(R^{\prime},\varepsilon)}{n+m}.
\label{eqn:Sddpp} 
\end{align}
Choosing $R=R^{\prime}$ in (\ref{eqn:Sddpp}), 
we have the following super-additive property: 
$$
(m+n){{\ExpF}}_{\tWo}_{m+n}^{*}(R,\varepsilon)\geq
 m {{\ExpF}}_{\tWo}_{m}^{*}(R,\varepsilon)
+n {{\ExpF}}_{\tWo}_{n}^{*}(R,\varepsilon), 
$$
from which 
$$
{{\ExpF}}_{\tWo}^{\ast}(R,\varepsilon) 
\defeq \lim_{n\to\infty} {{\ExpF}}_{\tWo, {\it n}}^{*}(R,\varepsilon)=
\lim_{n\to\infty}\left(\frac{-1}{n}\right) 
\log \tilde{\beta}^{*}_{n}(R,\varepsilon)
$$
exists and we have 
${{\ExpF}}_{\tWo}^{*}(R,\varepsilon)
=\sup_{n}{{\ExpF}}_{\tWo, {\it n}}^{*}(R,\varepsilon).$
Furthermore set 
$$
\tilde{\ExpF}^{*}(R) \defeq 
\lim_{\varepsilon \downarrow 0} \tilde{\ExpF}^{*}(R,\varepsilon).
$$
Our aim is to find explicit forms of the optimal power exponents 
${{\ExpF}}_{\tWo}^{*}(R,\varepsilon), \varepsilon \in (0,1)$ 
and ${{\ExpF}}_{\tWo}^{*}(R)$. We next define some quantities 
related to the characterizations of 
${{\ExpF}}_{\tWo}^{*}(R,\varepsilon)$ and 
${{\ExpF}}_{\tWo}^{*}(R)$. Define the function 
${{\ExpF}}_{\tWo, {\it n}}^{\star}(R)$ by
\begin{align*}
{{\ExpF}}_{\tWo, {\it n}}^{\star}(R)\defeq &
\max_{\varphi^{(n)}}
\left\{ \frac{1}{n} D(p_{\varphi^{(n)}({\lrvcx}){\lrvcy}}||
p_{\varphi^{(n)}({\lovrvcx})
                 {\lovrvcy}}):
\right.
\\
& \qquad \left. \frac{1}{n} \log ||\varphi^{(n)}||
\leq R \right\}. 
\end{align*}
By time sharing we have that 
\begin{align}
& {{\ExpF}}_{\tWo}_{m+n}^{\star}\left(
\frac{m R + n R^{\prime}}{m+n} \right) 
\geq \frac{n{{\ExpF}}_{\tWo}_{m}^{\star}(R)
 +n {{\ExpF}}_{\tWo}_{n}^{\star}(R^{\prime})}{m+n}.
\label{eqn:Sdd} 
\end{align}
Choosing $R=R^{\prime}$ in (\ref{eqn:Sdd}), we have the 
following super-additive property: 
$$
(m+n){{\ExpF}}_{\tWo}_{m+n}^{\star}(R)\geq
 m{{\ExpF}}_{\tWo}_{m}^{\star}(R)
+n{{\ExpF}}_{\tWo}_{n}^{\star}(R), 
$$
from which 
$$
{{\ExpF}}_{\tWo}^{\star}(R)
\defeq \lim_{n\to\infty} {{\ExpF}}_{\tWo, {\it n}}^{\star}(R)
$$
exists and we have
$\tilde{\ExpF}^{\star}(R)=\sup_{n}\tilde{\ExpF}_n^{\star}(R).$
We can show that the functions ${{\ExpF}}_{\tWo}^{\ast}(R,\varepsilon)$ 
and ${{\ExpF}}_{\tWo}^{\star}(R)$ satisfy the following properties:  

\begin{pr}\label{pr:prThetaTwo} We assume that 
$D(p_{XY}||q_{\overline{X}\,\overline{Y}})<\infty$.
Under this assumption we have the following: 
\begin{itemize}
\item[a)] The quantities 
${{\ExpF}}_{\tWo}^{\ast}(R,\varepsilon)$ and 
${{\ExpF}}_{\tWo}^{\star}(R)$ are monotone increasing 
functions of $R\geq 0$. Furthermore, for any $R\geq 0$, we have 
\begin{align*}
{{\ExpF}}_{\tWo}^{\ast}(R,\varepsilon), 
{{\ExpF}}_{\tWo}^{\star}(R)\leq D(p_{XY}||p_{\overline{X}\overline{Y}}).  
\end{align*} 

\item[b)] For any $R>0$ and any $\tau$ satisfying 
$\tau \in (0,$ $(1/4)R^2)$, we have
\begin{align*} 
& 0\leq {{\ExpF}}_{\tWo}^{\ast}(R+\tau,\varepsilon) - 
  {{\ExpF}}_{\tWo}^{\ast}(R,\varepsilon)
  \leq \sqrt{\tau}D(p_{XY}||q_{\overline{X}\,\overline{Y}}), 
\\
& 0\leq {{\ExpF}}_{\tWo}^{\star}(R+\tau) - 
        {{\ExpF}}_{\tWo}^{\star}(R)
 \leq \sqrt{\tau}D(p_{XY}||q_{\overline{X}\,\overline{Y}}). 
\end{align*}
\item[c)] For any $R,R^{\prime}>0$ and any 
$\lambda \in [0,1]$,
we have
\begin{align*} 
{{\ExpF}}_{\tWo}^{\ast}(\lambda  R + 
     \overline{\lambda} R^{\prime},\epsilon)
&\geq       \lambda  {{\ExpF}}_{\tWo}^{\ast}(R,\epsilon)
+\overline{\lambda} {{\ExpF}}_{\tWo}^{\ast} (R^{\prime},\epsilon),
\\
{{\ExpF}}_{\tWo}^{\star}
(\lambda R +\overline{\lambda} R^{\prime})
&\geq       \lambda  {{\ExpF}}_{\tWo}^{\star}(R)
+\overline{\lambda}  {{\ExpF}}_{\tWo}^{\star}(R^{\prime}).
\end{align*}
\end{itemize}
\end{pr}
}

\subsection{\small A Class of Information Sources}
\newcommand{\qXYZ}{q_{
 \,\overline{X}
 \,\overline{Y}
 \,\overline{Z}}}
\newcommand{\qSXYZ}{q_{\overline{S}
 \,\overline{X}
 \,\overline{Y}
 \,\overline{Z}}}
\newcommand{\pBarXYZ}{p_{
 \,\overline{X}
 \,\overline{Y}
 \,\overline{Z}}}
 \newcommand{\wHpXYZ}{\widehat{p}_{
 \,\overline{X}
 \,\overline{Y}
 \,\overline{Z}}}
In this subsection we explain a class of 
a pair of two DMSs specified with 
$(p_{XYZ},
q_{\overline{X}\,\overline{Y}\,\overline{Z}})$ 
for which we derive upper bounds of 
$ {\ExpF}_{\tWo}^{\ast}(R_1,R_2)
 ={\ExpF}_{\tWo}^{\ast}(R_1,R_2|p_{XYZ},$
$q_{\overline{X}\,\overline{Y}\,\overline{Z}}).$
By the definition of 
$q_{\overline{X}
  \,\overline{Y}
  \,\overline{Z}}$,
this joint distribution belongs to 
${\cal M}(p_{X},p_{Y},p_{Z})$.  
Let ${\cal S}$ be a finite set and 
$S \in {\cal S}$ be a random variable. We consider 
the case where the joint  distributions 
of $p_{SXYZ}$ and 
$q_{\overline{S}
    \,\overline{X}
    \,\overline{Y}
    \,\overline{Z}}$
satisfy the following three conditions:
\begin{align}
p_{SXYZ}&=(p_{SZ}, p_{X|SZ},p_{Y|SZ}),
 \label{eqn:SXYZovSXYZa}\\
q_{\overline{S}
  \,\overline{X}
  \,\overline{Y}
  \,\overline{Z}}
 &= (q_{\overline{S}\overline{Z}},
     q_{\overline{X}|\overline{S}\,\overline{Z}},
     q_{\overline{Y}|\overline{S}\overline{Z}}),
 \label{eqn:SXYZovSXYZb} \\
p_{S|Z}&=q_{\overline{S}|\overline{Z}},\:
  q_{\overline{X}\,\overline{Y}\,\overline{Z}}
  \in {\cal M}(p_X,p_Y,p_Z). 
 \label{eqn:SXYZovSXYZ}
\end{align}
The two conditions of 
(\ref{eqn:SXYZovSXYZa}) 
and (\ref{eqn:SXYZovSXYZb}) imply 
the following Markov chain relationships:
\begin{align*}
& X \leftrightarrow SZ \leftrightarrow Y,\:
 \overline{X}
  \leftrightarrow \overline{S}\,\overline{Z}
  \leftrightarrow \overline{Y}.
\end{align*}
It is obvious that for given $p_{SXYY}$ 
satisfying the condition (\ref{eqn:SXYZovSXYZa}), 
we can always choose  
$      
q_{\overline{S}
 \,\overline{X}
 \,\overline{Y}
 \,\overline{Z}}
$ so that it satisfies two conditions 
of (\ref{eqn:SXYZovSXYZb}) 
and (\ref{eqn:SXYZovSXYZ}).
We set 
\begin{align*}
{\cal C}_{\tWo}\defeq&\{ 
(p_{XYZ}, \qXYZ):
(p_{XYZ}, \qXYZ) \\
&\mbox{ satisfies }
(\ref{eqn:SXYZovSXYZa}), 
(\ref{eqn:SXYZovSXYZb}), \mbox{ and }(\ref{eqn:SXYZovSXYZ})
\mbox{ for some }S \}.
\end{align*}
As for a class of 
$(p_{XYZ},p_{\overline{X}\,
\overline{Y}\,
\overline{Z}})$, we set 
\begin{align*}
  {\cal C}\defeq \{(p_{XYZ},\pBarXYZ): 
 (p_{XYZ},\wHpXYZ^{{\cal M}(p_X,p_Y,p_Z)})
 \in {\cal C}_{\tWo}   \}.
\end{align*}
We next consider the special case of 
the condition (\ref{eqn:SXYZovSXYZb}) where 
$q_{\overline{S}\,
    \overline{X}\,
    \overline{Y}\,
    \overline{Z}}$ 
satisfies 
\begin{align}
  q_{\overline{S}\,
    \overline{X}\,
    \overline{Y}\,
    \overline{Z}}
=(
  q_{\overline{S}\,\overline{Z}},
  q_{\overline{X}|\overline{Z}},
  q_{\overline{Y}|\overline{Z}}). 
  \label{eqn:SXYZovSXYZd} 
\end{align}
The above condition is equivalent to   
$$
\overline{S}\markov 
\overline{Z}\markov (\overline{X},\overline{Y}),
\:
\overline{X}\markov 
\overline{Z} \markov \overline{Y}. 
$$
We set 
\begin{align*}
{\cal C}^{\prime}_{\tWo}\defeq&\{ 
(p_{XYZ}, \qXYZ):
(p_{XYZ}, \qXYZ) \\
&\mbox{ satisfies }
(\ref{eqn:SXYZovSXYZa}), 
(\ref{eqn:SXYZovSXYZ}), \mbox{ and }(\ref{eqn:SXYZovSXYZd})
\mbox{ for some }S \}.
\\
{\cal C}^{\prime}\defeq &\{(p_{XYZ},\pBarXYZ): 
 (p_{XYZ},\wHpXYZ^{{\cal M}(p_X,p_Y,p_Z)})
 \in {\cal C}^{\prime}_{\tWo}   \}.
\end{align*}
By definition it is obvious that 
$$
{\cal C}^{\prime}_{\tWo}
\subseteq {\cal C}_{\tWo},\: 
{\cal C}^{\prime}
\subseteq {\cal C}. 
$$ 
In the following argument we always assume 
that $(p_{XYZ},p_{\overline{X}\,
\overline{Y}\,
\overline{Z}})$ always belongs to to the set
${\cal C}$.

\subsection{\small Explicit Upper Bound of 
${{\ExpF}}_{\tWo}^{\ast}(R_1,R_2,\vep)$ 
}

%

In this subsection we derive an explicit upper bound 
of ${{\ExpF}}_{\tWo}^{\ast}(R_1,R_2,\vep)$ under the 
assumption of $(p_{XYZ},\pBarXYZ) \in {\cal C}$. 
We define several quantities to state our main result. 
Let $U$, $V$, $W$
be three auxiliary random variables taking values in the 
finite sets ${\cal U}$, ${\cal V}$, and ${\cal W}$, 
respectively. 
A joint distribution 
$p_{UVWXY}$ of four random variables $U,V,X,Y$ has 
the marginal distribution $p_{XY}$. 
For simplicity of notation, we omit the suffix of joint 
probability distribution to simply write $p=p_{UVWXYZ}$.
Similar notations are used for other joint distributions
of ${\cal P}({\cal U} 
       \times{\cal V} \times{\cal W}
       \times{\cal X} \times{\cal Y} 
       \times{\cal Z})$.
Define 
three subsets 
of 
 ${\cal P}({\cal U}
     \times{\cal V}
     \times{\cal W}
     \times{\cal X}
     \times{\cal Y}
     \times{\cal Z}
     )$
by
\begin{align*}
&{\cal P} (\irOlg{p_{XYZ}})
\defeq 
\{\irOlg{p}: 
\pa \irOlg{\cal U} \pa \leq \pa {\cal X} \pa+5,
\pa \irOlg{\cal V} \pa \leq \pa {\cal Y} \pa+5,
  \pa \irOlg{{\cal W}} \pa \leq 5,
\\
& \qquad\irOlg{p}=(\irOlg{p_{U|XW}},\irOlg{p_{V|YW}}, 
                   \irOlg{p_{XY}},p_{Z|XY}, p_W) \},
\\
&\wt{\cal P}^{\rm (out)}(p) 
\defeq 
\{ \wt{p}:
   \wt{p}_{WUX}=p_{WUX},
   \wt{p}_{WVY}=p_{WVY},
\\
& \qquad 
\wt{p}_{UVSZ}={p}_{UVSZ}.
\}
\end{align*}
We set 
\begin{align*}
&{\cal F}^{(\rm out)} (R_1,R_2|p_{XYZ})
\defeq 
 \{p \in {\cal P}(p_{XYZ}): 
\\
&\qquad\quad
       R_1\geq I(U;X|WSZ), R_2\geq I(V;Y|WSZ),
\}.
\end{align*}
For $p\in {\cal P} (p_{XYZ})$, set             
\begin{align*}
& \hat{q}^{(\wt{p}_{UVWXY})}
=\hat{q}^{(\wt{p}_{UVWXY})}_{UVW
{X}{Y}\,\overline{Z}}
\defeq (\wt{p}_{UVWXY}, q_{\overline{Z}|\overline{X}\,\overline{Y}}),
\\
& \wt{q}^{(\wt{p}_{UVW|XY})}
 =\wt{q}^{(\wt{p}_{UVW|XY})}_{UVW
\overline{X}\,\overline{Y}\,\overline{Z}}
\defeq (\wt{p}_{UVW|XY}, q_{\overline{X}\,\overline{Y}\,\overline{Z}}) .
\end{align*}
Let $\Lambda\defeq (U,V,W,X,Y,Z)$.
Set 
\begin{align*}
&\Upsilon=\Upsilon(\wt{p}_{S\Lambda},
 q_{\overline{S}|
      \overline{X}\,
      \overline{Y}\,
      \overline{Z}})  
:=D(\wt{p}_{S|\Lambda}||
   q_{\overline{S}|
      \overline{X}\,
      \overline{Y}\,
      \overline{Z}}|\wt{p})
\\
&\:\:-D(\wt{p}_{XY|UVWSZ}||
 \wt{p}_{X|UWSZ}\times 
 \wt{p}_{Y|VWSZ}|\wt{p}_{UVWSZ}) 
\\
&=D(\wt{p}_{S|\Lambda}||
   q_{\overline{S}|
      \overline{X}\,
      \overline{Y}\,
      \overline{Z}}|\wt{p})
-I_{\wt{p}}(X_U;Y_V|WSZ).
\end{align*}

Define
\begin{align*}
& 
E_{\tWo}^{(\rm u)}(p)
\defeq %
\min_{\wt{p}\in \wt{\cal P}^{\rm (out)}(p)}
\left\{\Upsilon +
D(\wt{p}||\wt{q}^{(\wt{p}_{UVW|XY})})\right\}
\\
&=\min_{\wt{p}\in \wt{\cal P}^{\rm (out)}(p)}
\Bigl\{\Upsilon +
D(\wt{p}_{XY}||q_{\overline{X}\,\overline{Y}})
\\
& \quad +D(\wt{p}_{Z|UVWXY}||
      q_{\overline{Z}|\overline{X}
       \,\overline{Y}}|\wt{p}_{UVWXY})
\Bigr\},
\\
&{{\ExpF}}_{\tWo}^{(\rm u)}(R_1,R_2) 
\defeq 
\max_{p
\in {\cal F}^{\rm (out) }(R_1,R_2|p_{XYZ})}
E_{\tWo}^{(\rm u)}(p).
\end{align*}
Here we consider the case of  
$(p_{XYZ},\pBarXYZ)\in $ ${\cal C}^{\prime}$.
In this case we derive an upper bound of 
$\ExpF^{\ast}(R,\vep)$ better than 
$E_{\tWo}^{(\rm u)}(p)$.
We set    
\begin{align*}
&\underline{\Upsilon}=
\underline{\Upsilon}(\wt{p}):
=I_{\wt{p}}(S;WXY|UVZ)
\\
&\:-D(\wt{p}_{XY|UVWSZ}||
 \wt{p}_{X|UWSZ}\times \wt{p}_{Y|VWSZ}|\wt{p}_{UVWSZ}) 
\\
&=I_{\wt{p}}(S;WXY|UVZ)-I_{\wt{p}}(X_U;Y_V|WSZ).
\end{align*}
Define
\begin{align*}
& 
E_{\tWo}^{(\rm u^{\prime})}(p)
\defeq %
\min_{\wt{p}\in \wt{\cal P}^{\rm (out)}(p)}
\left\{\underline{\Upsilon} +
D(\wt{p}||\wt{q}^{(\wt{p}_{UVW|XY})})\right\}
\\
&=\min_{\wt{p}\in \wt{\cal P}^{\rm (out)}(p)}
\Bigl\{\underline{\Upsilon} +
D(\wt{p}_{XY}||q_{\overline{X}\,\overline{Y}})
\\
& \quad +D(\wt{p}_{Z|UVWXY}||
      q_{\overline{Z}|\overline{X}
       \,\overline{Y}}|\wt{p}_{UVWXY})
\Bigr\},
\\
&{{\ExpF}}_{\tWo}^{(\rm u^{\prime})}(R_1,R_2) 
\defeq 
\max_{p
\in {\cal F}^{\rm (out) }(R_1,R_2|p_{XYZ})}
E_{\tWo}^{(\rm u^{\prime})}(p).
\end{align*}

\newcommand{\AsZZ}{
We next state some regularly conditions we assume for 
$p_{XY}$, $p_{\overline{X}\,\overline{Y}}$ 
$\in {\cal P}({\cal X}\times{\cal Y})$. Those are as follows: 

{\it Condition:} 
\begin{itemize}
\item[C1:]
The joint distribution $\irOlg{p_{XYZ}}$ of 
$(\irOlg{X}, \irOlg{Y})$ 
is {\it indecomposable} if there are no functions 
$f$ and $g$ with respective domains 
${\cal X}$ and ${\cal Y}$ so that 
\begin{itemize}
\item[(i)]  
$\Pr \left\{f(\irOlg{X},\irOlg{Y}) = g(\irOlg{Z})=1 \right\}$ 
and 
\item[(ii)] $f(X,Y)$ takes at least two valued with non-zero probability. 
\end{itemize}
\item[C2:]
On $p_{\overline{X}\,
       \overline{Y}\,
       \overline{Z}}$, we assume that 
${\rm Supp}(p_{\overline{X}
             \,\overline{Y}
             \,\overline{Z}})
={\cal X}\times{\cal Y}\times{\cal Z}$. 
It is obvious that under this condition,  
${\rm Supp}(\irBr{q_{\overline{X}\,\overline{Y}}})
={\cal X}\times{\cal Y}\times{\cal Z}$.
\end{itemize}

Let 
$$
c_{XYZ}\defeq 
\sup_{\scs \scs |{\cal T}| \leq 
|{\cal X}||{\cal Y}|+2,
       \atop{\scs T \markov (X,Y) \markov Z, 
             {\scs I(T;XY)>0
       }}} 
 \frac{I(T;Z)}{I(T;XY)}.
$$ 
According to Ahlswede {\it et. al} 
(1976) \cite{ahlswede:76}, 
we have the following result:
\begin{lm}\label{lm:LemAG} For the following 
two statements a) and b), we have that 
the statement a) is equivalent to 
the statement b).
\begin{itemize}
\item[a)] $p_{XYZ}$ is indecomposable.
\item[b)] $c_{XYZ} \in (0,1)$.
\end{itemize}
\end{lm}
}

\newcommand{\DeLPP}{
We next state some regularly 
conditions we assume for 
$p_{XY}$, $p_{\overline{X}\,\overline{Y}}$ 
$\in {\cal P}({\cal X}\times{\cal Y})$. 
Those are as follows: 

{\it Condition:} 
\begin{itemize}
\item[C1:]
The joint distribution 
$\irOlg{p_{XY}}$ of 
$(\irOlg{X}, \irOlg{Y})$ 
is {\it indecomposable} if there 
are no functions 
$f$ and $g$ with respective domains 
${\cal X}$ and ${\cal Y}$ so that 
\begin{itemize}
\item[(i)]  
$\Pr \left\{f(\irOlg{X}) 
= g(\irOlg{Y})=1 \right\}$ 
and 
\item[(ii)] $f(X)$ takes at 
least two valued with non-zero probability. 
\end{itemize}
\item[C2:]
On $p_{\overline{X}\,
       \overline{Y}}$, we assume that 
${\rm Supp}(p_{\overline{X}\,\overline{Y}})
={\cal X}\times{\cal Y}$. 
It is obvious that under this condition, 
${\rm Supp}(\irBr{q_{\overline{X}\,\overline{Y}}})
={\cal X}\times{\cal Y}$.
\end{itemize}

Let 
$$
c_{XY}\defeq 
\sup_{\scs \scs |{\cal Z}| \leq |{\cal X}|+2,
       \atop{\scs Z \markov X \markov Y, 
             {\scs I(Z;X)>0
       }}} 
 \frac{I(Z;Y)}{I(Z;X)}.
$$ 
According to Ahlswede {\it et. al} 
(1976) \cite{ahlswede:76}, 
we have the following result:
\begin{lm}\label{lm:LemAG} For the following 
two statements a) and b), we have that 
the statement a) is equivalent to 
the statement b).
\begin{itemize}
\item[a)] $p_{XY}$ is indecomposable.
\item[b)] $c_{XY} \in (0,1)$.
\end{itemize}
\end{lm}
}

We have the following property for 
${{\ExpF}}_{\tWo}^{(\rm u)}(R_1,R_2)$. 
\begin{pr}\label{pr:prTwoE} $\quad$
\begin{itemize}
\item[a)] 
Let $\check{\cal P}^{({\rm out})}(p_{XYZ})$ 
be a set obtained by deleting the conditions 
on $|{\cal U}|$, $|{\cal V}|$, and 
$|{\cal W}|$ 
appearing in 
${\cal P}^{({\rm out})}
(p_{XYZ})$.
We define 
$\check{{\ExpF}}_{\tWo}^{(\rm u)}(R_1,R_2)$ and 
$\check{{\ExpF}}_{\tWo}^{(\rm u^{\prime})}(R_1,R_2)$ 
based on $\check{\cal P}^{({\rm out})}
(p_{XYZ})$. 
Then we have 
\begin{align*}
& \check{{\ExpF}}_{\tWo}^{\rm (u)}(R_1,R_2)
      ={{\ExpF}}_{\tWo}^{\rm (u)}(R_1,R_2),
\\      
& \check{{\ExpF}}_{\tWo}^{\rm (u^{\prime})}
(R_1,R_2)
      ={{\ExpF}}_{\tWo}^{\rm (u^{\prime})}
(R_1,R_2). 
\end{align*}      
\item[b)]
${{\ExpF}}_{\tWo}^{\rm (u)}(R_1,R_2)$
are
${{\ExpF}}_{\tWo}^{\rm (u)}(R_1,R_2)$ 
monotone increasing and convex 
upward functions for $(R_1,R_2)\geq (0,0)$.
\item[c)] For any $R_i\geq 0,i=1,2$, we have 
\begin{align*}
0&\leq {{\ExpF}}_{\tWo}^{\rm (u^{\prime})}(R_1,R_2)
 \leq {{\ExpF}}_{\tWo}^{\rm (u)}(R_1,R_2)
\\
 &\leq D(p_{Z|XY}||q_{\overline{Z}|
                     \overline{X} 
                   \,\overline{Y}}|p_{XY})
              +D( p_{XY}||
       q_{\overline{X}\,
          \overline{Y}})
\\
&=D(p_{XYZ}||q_{\overline{X}
              \,\overline{Y} 
              \,\overline{Z}}).
\end{align*}
Specifically, when 
\begin{align*}
&R_1\geq H(X|SZ),R_2\geq H(Y|SZ), 
\end{align*}
we have the following:
\begin{align*}
& 
  {{\ExpF}}_{\tWo}^{\rm (u)}(R_1,R_2) 
\\
&= D(p_{Z|XY}||q_{\overline{Z}|
                  \overline{X} 
                \,\overline{Y} 
                 }|p_{XY}) 
   +D( p_{XY}||
       q_{\overline{X}\,
          \overline{Y}})
\\
&=D(p_{XYZ}||q_{\overline{X}
              \,\overline{Y} 
              \,\overline{Z}}). 
\end{align*}
We have the same bounds for 
${{\ExpF}}_{\tWo}^{\rm (u^{\prime})}(R_1,R_2)$.   
\item[d)]
Under the assumption 
$(p_{XYZ},\pBarXYZ) \in {\cal C}^{\prime}$,
we have 
$$
     E_{\tWo}^{({\rm u^{\prime}})}(R_1,R_2)
\leq E_{\tWo}^{({\rm u})}(R_1,R_2).
$$
\end{itemize}
\end{pr}

Our main result is the following:
\begin{Th}\label{th:TwoSidemainTh}
We assume that $(p_{XYZ},\pBarXYZ)
\in {\cal C}$. Then we have 
that for any $\vep\in (0,1)$ and 
any $R_i\geq 0,i=1,2$, we have 
$$
E_{\tWo}^{\ast}(R_1,R_2,\vep)
\leq 
\frac{1}{\overline{\vep}} 
E_{\tWo}^{({\rm u})}(R_1,R_2).
$$
Specifically, we have 
$$
E_{\tWo}^{\ast}(R_1,R_2)
\leq E_{\tWo}^{({\rm u})}(R_1,R_2).
$$
We next assume $(p_{XYZ},\pBarXYZ)
\in {\cal C}^{\prime}$. Then we have 
that for any $\vep\in (0,1)$ and 
any $R_i\geq 0,i=1,2$, we have 
$$
E_{\tWo}^{\ast}(R_1,R_2,\vep)
\leq 
\frac{1}{\overline{\vep}} 
E_{\tWo}^{({\rm u^{\prime}})}(R_1,R_2).
$$
Specifically, we have 
$$
E_{\tWo}^{\ast}(R_1,R_2)
\leq E_{\tWo}^{({\rm u^{\prime}})}(R_1,R_2).
$$
\end{Th}

We can prove this theorem by the coupling of 
a simple bounding by Wen et. al \cite{DBLP:journals/corr/abs-2608-23465} 
with the standard single letter characterization 
technique in the multi-user information theory.

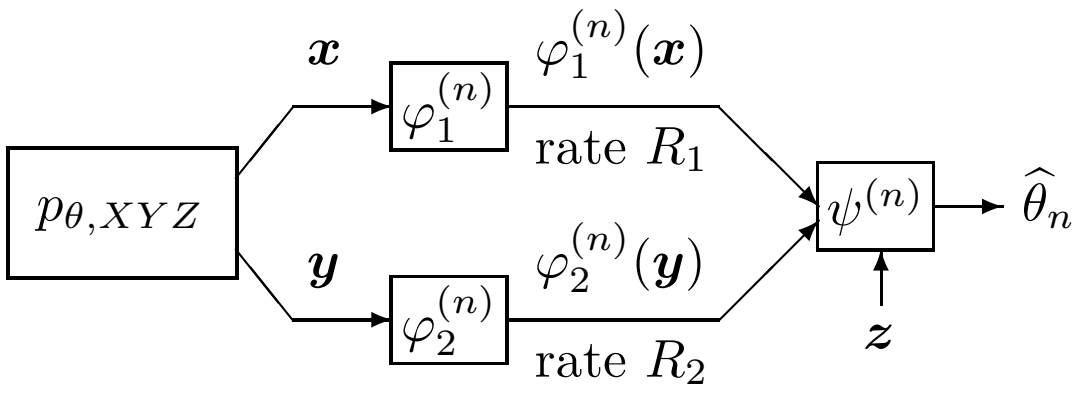
\begin{figure}[t]
\setlength{\unitlength}{0.94mm}

\begin{picture}(84,35)(2,4)



\put(3,16){\framebox(16,9)}
\put(5,20){$p_{\theta,XYZ}$}

\put(19,23){\line(4,5){4}}
\put(19,18){\line(4,-5){4}}

\put(24,31){${{\vcx}}$}
\put(23,28){\vector(1,0){7}}
\put(24,16){${{\vcy}}$}
\put(23,13){\vector(1,0){7}}

\put(30,25){\framebox(8,6){$\varphi_1^{(n)}$}}
\put(40,31){$\varphi_1^{(n)}({{\vcx}})$}
\put(40,24){rate $R_1$}
\put(30,10){\framebox(8,6){$\varphi_2^{(n)}$}}

\put(38,28){\line(1,0){15}} 
\put(38,13){\line(1,0){15}}

\put(40,16){$\varphi_2^{(n)}({{\vcy}})$}
\put(40,9){rate $R_2$}

\put(53,28){\vector(1,-1){7}}

\put(53,13){\vector(1,1){7}}

\put(60,18){\framebox(8,6){$\psi^{(n)}$}}

\put(63.1,11){$\vcz$}
\put(64.4,14){\vector(0,1){4}}


\put(68,21){\vector(1,0){5}}
\put(73,20){ $\widehat{\theta}_n$ }
\end{picture}

\vspace*{-5mm}
\caption{
Parameter estimation under multiterminal data compression 
}
\label{fig:MultiStatThr}
\vspace*{-5mm}
\end{figure}
\section{\normalsize Distributed 
Parameter Estimation}
In this section we deal with the distributed 
parameter estimation problem at positive rates.

Suppose that a family 
$$
\left\{p_{\theta, XYZ}=
\{p_{\theta, XYY}(x,y,z)
\}_{(x,y,z)\in {\cal X}\times{\cal Y}\times{\cal Z}}
\right\}_{\theta \in \Theta}
$$
of joint distribution on ${\cal X}\times {\cal Y}$ 
is given. Here $\Theta$ is an open subset of 
the real line and $p_{\theta, XYZ}(x,y,z)$ 
is assumed to be a twice continuously 
differentiable function of $\theta\in \Theta$.
We consider the distributed data compression 
system with universal encoder 
$\varphi^{(n)}_i,i=1,2$ and decoder 
$\psi^{(n)}$. The system is shown in 
Fig. \ref{fig:MultiStatThr}. 
We denote by 
$(\rvcx_{\theta},\rvcy_{\!\theta},\rvcz_{\theta})$ 
an i.i.d. random variables
of blocklength $n$ subject to 
joint probability distribution $p_{\theta, XYZ}$.
In general, an estimator $\widehat{\theta}_n$ of 
the parameter $\theta$ at decoder is written as 
$$
\widehat{\theta}_n=\psi^{(n)}(
\varphi_1^{(n)}(\rvcx_{\theta}),
\varphi_2^{(n)}(\rvcy_{\!\theta}),
\rvcz_{\theta}).
$$
Fix 
$R_i>0, i=1,2$.
A sequence $\{\widehat{\theta}\}_{n\geq 1}$ of 
estimators is said to be $(R_1,R_2)$-achievable
if for any $\theta \in \Theta$ and 
any $\tau>0$,  
\begin{align*}
&\limsup_{n\to \infty} 
\frac{1}{n}\log ||\varphi_i^{(n)}|| \leq R_i,i=1,2,\\
& \lim_{n\to\infty}
\Pr\left\{ |\hat{\theta}_n-\theta|\geq \tau\right\}=0.
\end{align*}
Let the set of all $(R_1,R_2)$-achievable 
$\{\widehat{\theta}\}_{n\geq 1}$ be denoted by 
$\Psi(R_1,R_2)$. We set 
\begin{align*}
& F^{\ast}(\theta|R_1,R_2)
\\
& \defeq 
 \sup_{\scs 
 \left\{\widehat{\theta}_n\right\}_{n\geq 1} 
\atop{\scs \in {\Psi}(R_1,R_2)}}
\lim_{\tau\to 0}
\lim_{n\to\infty}
\frac{1}{\tau^2 n}
  \log \frac{1}
  {\Pr
\left\{|\widehat{\theta}_n-\theta|\geq
\tau\right\}}. 
\end{align*}
Our aim is to find an explicit form 
of $F^{\ast}(\theta|R_1,R_2)$. We set
\begin{align*}
& \ExpF^{\star}(R_1,R_2|\theta,\theta+\tau)
\defeq \ExpF^{\star}(R_1,R_2|
p_{\theta+\tau,XYZ},p_{\theta,XYZ}),
 \\
& \ExpF^{\star}(R_1,R_2|\theta,\theta-\tau)
\defeq \ExpF^{\star}(R_1,R_2|
p_{\theta-\tau,XYZ},p_{\theta,XYZ}).
\end{align*}
Then we have the following proposition:
\begin{pro}\label{pro:proEstimate}
\begin{align*}
& F^{\ast}(\theta|R_1,R_2)
 \leq \lim_{\tau\to 0}\frac{1}{\tau^2}
\min\{\ExpF^{\star}(R_1,R_2|\theta,\theta+\tau), 
\\
&\qquad\qquad \qquad\qquad \qquad
\ExpF^{\star}(R_1,R_2|\theta,\theta-\tau)\}.
\end{align*}
\end{pro}

Based on this proposition we derive an upper 
bound of $F^{\ast}(\theta|R_1,R_2)$. 
We first look at the following quantity:
\begin{align*}
& \ExpF_{\oNe}(
p_{\theta+\tau,X}
\times p_{\theta+\tau,Y}
\times p_{\theta+\tau,Z},
p_{\theta,XYZ})
\\
&=D({\cal M}(p_{\theta+\tau,X},
             p_{\theta+\tau,Y},
             p_{\theta+\tau,Z}
             )||p_{\theta,XYZ}). 
\end{align*}

\begin{figure}[t]
\bc
\includegraphics[width=7.0
cm]{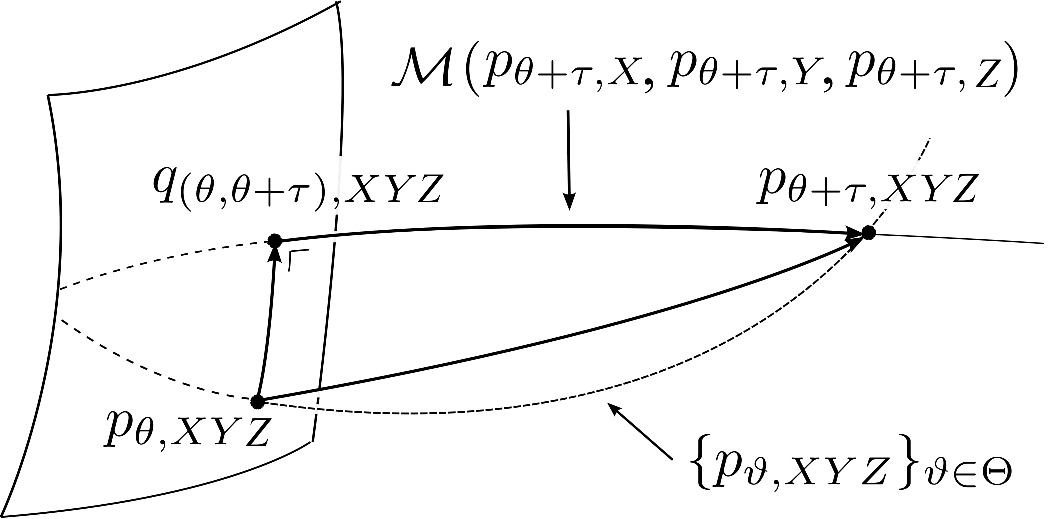}
\ec

\vspace*{-2mm}
\caption{
Pythagorean theorem for parameter estimaion.
}
\label{fig:PhthagoEst}
\vspace*{-4mm}
\end{figure}
Let 
$q_{(\theta,\theta+\tau),XYZ}$ be 
the unique probability distribution 
which attains the minimization defining 
$\ExpF_{\oNe}(p_{\theta+\tau,X}
\times $ $p_{\theta+\tau,Y}
\times p_{\theta+\tau,Z}, p_{\theta,XYZ}).$
We have the following \\ Pythagorean theorem:
\vspace*{-3mm}
\begin{align*}
&D(p_{\theta+\tau, XYZ}||p_{\theta, XYZ})
=D(p_{\theta+\tau, XYZ}
  ||q_{(\theta,\theta+\tau),XYZ})
\\
& \qquad + D(q_{(\theta,\theta+\tau),XYZ}
      ||p_{\theta, {X}{Y}Z}).
\end{align*}
Pythagorean theorem is shown in
Fig. \ref{fig:PhthagoEst}. 
We set 
\begin{align*}
& \ExpF_{\oNe}(\theta,\theta+\tau)
\defeq 
\ExpF_{\oNe}(p_{\theta+\tau,X}
      \times p_{\theta+\tau,Y}
      \times p_{\theta+\tau,Z},
p_{\theta,XYZ}),
\\
&{\ExpF}_{\tWo}^{(\rm u)}
(R_1,R_2|\theta, \theta+\tau)
\\
& \defeq {\ExpF}_{\tWo}^{(\rm u)}
(R_1,R_2|         p_{\theta+\tau,XYZ},
          q_{(\theta,\theta+\tau),XYZ}).  
\end{align*}
In a similar manner we define  
$q_{(\theta,\theta-\tau),XYZ}$, 
$\ExpF_{\oNe}(\theta,\theta-\tau)$, 
and ${\ExpF}_{\tWo}^{(\rm u)}
(R_1,R_2|\theta,\theta-\tau)$.
Since $p_{\theta,XYZ}$
is twice differentiable, we have 
\begin{align}
&
\lim_{\tau \to 0} \frac{1}{\tau^2}
\ExpF_{\oNe}(\theta,\theta+\tau)
=\lim_{\tau \to 0} \frac{1}{\tau^2}
\ExpF_{\oNe}(\theta,\theta-\tau).
\label{eqn;EoNeEquality}
\end{align}
We denote the common value of 
the equality (\ref{eqn;EoNeEquality}) by $F_{\oNe}(\theta)$.  
By some analytical argument we can prove the 
following:
\begin{align}
&
\lim_{\tau \to 0} \frac{1}{\tau^2}
{\ExpF}_{\tWo}^{(\rm u)}
(R_1,R_2|\theta,\theta+\tau) 
\notag\\
&=
\lim_{\tau \to 0} \frac{1}{\tau^2}
{\ExpF}_{\tWo}^{(\rm u)}
(R_1,R_2|\theta,\theta-\tau).
\label{eqn;EtWoEquality}
\end{align}
We denote the common value of 
the equality (\ref{eqn;EtWoEquality}) by 
$F_{\tWo}^{(\rm u)}(\theta|R_1,R_2)$. 
From Theorems \ref{th:WkConv}, 
     \ref{th:TwoSidemainTh} and 
Propositions \ref{pro:proTheta},\ref{pro:proEstimate}, 
we have the following:
\begin{Th}\label{mainThEstim}
For any $R_i,i=1,2$ and 
any $\theta \in \Theta$, 
\begin{align*}
&F^{\ast}(\theta|R_1,R_2)\leq F_{\oNe}(\theta)
+F_{\tWo}^{(\rm u)}(\theta|R_1,R_2). 
\end{align*}
\end{Th}

{\small
\bibliographystyle{IEEEtran}
\bibliography{RefEdByOh}
}
\end{document}